\pdfoutput=1
\documentclass[11pt,a4paper]{article}
\usepackage[T1]{fontenc}
\usepackage{lmodern}
\usepackage[margin=2.5cm]{geometry}
\usepackage{amsmath,amssymb}
\usepackage{booktabs,longtable,array,tabularx}
\usepackage{xcolor}
\usepackage{graphicx}
\usepackage{colortbl}
\newcommand{\mt}[1]{\textsf{#1}}
\definecolor{famrow}{gray}{0.94}
\usepackage[numbers,sort&compress]{natbib}
\usepackage[labelfont=bf]{caption}
\usepackage{hyperref}
\expandafter\def\expandafter\UrlBreaks\expandafter{\UrlBreaks\do\-\do\_\do a\do b\do c\do d\do e\do f\do g\do h\do i\do j\do k\do l\do m\do n\do o\do p\do q\do r\do s\do t\do u\do v\do w\do x\do y\do z\do A\do B\do C\do D\do E\do F\do G\do H\do I\do J\do K\do L\do M\do N\do O\do P\do Q\do R\do S\do T\do U\do V\do W\do X\do Y\do Z\do 0\do 1\do 2\do 3\do 4\do 5\do 6\do 7\do 8\do 9}
\hypersetup{colorlinks=true,linkcolor=blue,citecolor=blue,urlcolor=blue}

\newcommand{\prelim}[1]{#1}

\title{Conformal Prediction for Time-Series Forecasting:\\
A Large-Scale Empirical Study}
\author{Valery Manokhin\thanks{For all queries contact the first author: \texttt{val@valeriy.ai}.}\\\small Independent Researcher \and
Bek-Myrza Nurmatov\\\small Leuphana University L\"uneburg \and
Prajwal Sreenivas \and
Lichen Liang\\\small Independent Researcher}
\date{Draft}

\begin{document}
\maketitle

\begin{abstract}
Conformal prediction has become the most successful way to put prediction intervals around time-series forecasts.
Many conformal methods for time series have appeared since 2021, but each was tested on a few datasets, against a
few rivals, under its own protocol. We report the first large-scale study of them: 33 published methods in
58 configurations, plus eight non-conformal baselines, \prelim{66} configurations in all, run on 50,143 series from
158 public datasets at eleven interval levels under one rolling-origin protocol. Methods that wrap a point
forecaster share the same one, so their differences come from the conformal layer. We introduce a metric for the
comparison, the relative conformal weighted interval score (rcWIS). Like RMSSE in the M5 competition, it divides a
method's error by that of a simple reference on the same series; here the reference is split conformal prediction
on the same point forecasts. Its complement, the probabilistic forecast value added (PFVA $=1-$rcWIS), is the share
by which a method improves on split conformal prediction. Missing, infinite or inverted forecasts and declined levels
are scored as failures, not dropped. We find, first, that many methods of the last five years do not beat split
(inductive) conformal prediction, which Papadopoulos et al.\ introduced in 2002 for data that are not time series:
\prelim{18} configurations have a 95\% bootstrap interval of rcWIS entirely below one, \prelim{8} have one that
contains one, and \prelim{39} are worse. Second, \prelim{65 of 66} configurations cover less than they promise at
the 90\% level (median coverage \prelim{84\%}). Third, the scoring of failures decides rankings: widely used
implementations leave failed cells out of their scores; when the series a method fails on are dropped, the
adaptive method of the R package conformalForecast moves from \prelim{64th} place to \prelim{first}. Fourth, a
training-free method, Conformal Seasonal Pools, ranks first.
\end{abstract}


\noindent\textbf{DOI:} \href{https://doi.org/10.5281/zenodo.24715782}{10.5281/zenodo.24715782} (Zenodo).

\section{Introduction}

A point forecast without a statement of its uncertainty is of limited use for decisions. Conformal prediction
\cite{vovk2005algorithmic,shafer2008tutorial,manokhin2026acp} attaches prediction intervals to any forecaster and guarantees coverage
under exchangeability. It has become the most successful way to put prediction intervals around time-series forecasts
\cite{gibbs2021adaptive,xu2021enbpi,zaffran2022agaci,xu2023spci,angelopoulos2023pid,
barber2023nexcp,stocker2025gentle,manokhin2022awesome}.

\paragraph{Prediction intervals in forecasting competitions.} The M4 competition was the first M competition to ask
for prediction intervals as well as point forecasts \cite{makridakis2020m4}. Grushka-Cockayne and Jose examined its
twenty valid interval submissions and found that most were too narrow: the individual methods did not estimate their
uncertainty correctly \cite{grushkacockayne2020m4intervals}. Conformal prediction addresses this directly, because it
calibrates the interval on the forecaster's own past errors. In the Kaggle community competition ``Probabilistic
forecasting I: Temperature'' (2024), the winning entry used conformalized quantile regression on a gradient-boosted
model, and the second-placed entry also used conformal intervals \cite{kaggle2024temperature}.

\paragraph{The growth of conformal prediction.} The number of conformal papers has grown fast. NeurIPS published 5
papers with ``conformal'' in the title in 2021 and 47 in 2026; ICML published 4 and 47 (Section~\ref{sec:related}).
\href{https://github.com/valeman/awesome-conformal-prediction}{Awesome Conformal Prediction} \cite{manokhin2022awesome}
is a curated list of papers, tutorials, books and software that the first author has kept since 2022. Its section
``Conformal Prediction for Time Series Forecasting'' alone lists 58 entries.

\paragraph{From a new idea to the default.} Conformal forecasting is more recent. Before 2021, NeurIPS, ICML and ICLR
had published no conformal method built for time-series forecasting; the closest earlier work, at the Conference on
Learning Theory in 2018, extended conformal inference to dependent data, time series included
\cite{chernozhukov2018exact}. In 2021 Xu and Xie published ensemble intervals \cite{xu2021enbpi}, Gibbs and Cand\`es
published adaptive conformal inference \cite{gibbs2021adaptive}, and Stankevi\v{c}i\={u}t\.e et al.\ published
conformal forecasting for recurrent networks \cite{stankeviciute2021conformal}. Since
then, every major venue has published new methods each year. Today every major forecasting library that we examined
ships conformal prediction (Table~\ref{tab:libraries}), and it is the standard way to produce prediction intervals in
open-source forecasting software.

\begin{table}[t]
\centering
\caption{Conformal prediction in open-source forecasting software.}\label{tab:libraries}
\small
\begin{tabularx}{\textwidth}{@{}>{\raggedright\arraybackslash}p{3.3cm}p{1.5cm}>{\raggedright\arraybackslash}X@{}}
\toprule
Library & Language & Conformal methods documented \\
\midrule
StatsForecast \cite{nixtlaverse2026} & Python & Conformal intervals from cross-validation residuals for every model; also ships Conformal Seasonal Pools \\
MLForecast \cite{nixtlaverse2026} & Python & Conformal intervals from cross-validation residuals (distribution and error variants) \\
NeuralForecast \cite{nixtlaverse2026} & Python & Conformal intervals from cross-validation residuals for neural models \\
sktime \cite{sktime} & Python & Conformal interval wrapper for any forecaster; EnbPI forecaster \\
Darts \cite{herzen2022darts} & Python & Split conformal models for any pre-trained global model, with and without quantile regression \\
skforecast \cite{skforecast} & Python & Conformal intervals for its machine learning forecasters \\
NeuralProphet \cite{triebe2021neuralprophet} & Python & Split conformal (absolute residual) and conformalized quantile regression \\
MAPIE \cite{cordier2023mapie} & Python & EnbPI and adaptive conformal inference for time series \\
conformalforecast \cite{nixtla_conformalforecast} & Python & Split, NexCP, adaptive and aggregated adaptive conformal inference for time series (Nixtla) \\
conformalForecast \cite{wang2026conformalforecast} & R & Split, weighted, adaptive, PID and multi-step conformal prediction \\
caretForecast \cite{akay2026caretforecast} & R & Conformal regressor on residuals from rolling calibration windows, for any caret model \\
\href{https://github.com/valeman/pyconformal}{pyconformal} \cite{pyconformal,manokhin2026pyconformalpaper} & Python & More than fifty conformal methods for tabular data and time series; \url{https://github.com/valeman/pyconformal} \\
csp-forecaster \cite{cspforecaster,manokhin2026csp} & Python & Conformal Seasonal Pools; \url{https://github.com/valeman/csp-forecaster} \\
\bottomrule
\end{tabularx}
\end{table}

Practitioners who want to use these methods must choose one, and the literature does not tell them which. Each
method is evaluated by its authors, typically on one to four real datasets and against a few rivals, with its own
forecaster, data split and metrics. Results from different papers are rarely comparable, and many papers do not state
the full protocol. The one benchmark of conformal forecasting methods that we know of is a small study: eight methods
on one collection of monthly sales series, with one forecaster and one level \cite{sabashvili2026benchmark}.

This paper reports the first large-scale empirical study of conformal prediction methods for time-series forecasting.
Its contributions are:
\begin{enumerate}
\item A study at scale. We compare 33 published conformal methods in 58 configurations, and eight baselines:
\prelim{66} configurations in total. They run on 158 public datasets from eleven sources (50,143 series), at eleven
levels, on data from sub-minute to yearly frequency.
\item One protocol. Every method sees the same series, the same lags and the same rolling-origin schedule. Methods
that wrap a point forecaster use the same point forecaster, so among them the differences in the results are
differences in the conformal layer. Methods with their own centre are compared as complete forecasting systems.
\item A metric for conformal forecasting. We define the relative conformal weighted interval score (rcWIS): the
weighted interval score of a method divided by that of split conformal prediction on the same point forecasts, series
and steps, with every failure scored, combined by geometric mean over groups of sources (Section~\ref{sec:evaluation}).
It follows the scaled metrics of the forecasting competitions, such as RMSSE in M5, but replaces their naive reference
by the simplest conformal method, so that a value below one means that the method's extra machinery improves on split
conformal prediction. Its complement, the probabilistic forecast value added (PFVA $=1-$rcWIS), carries the Forecast
Value Added discipline of point forecasting over to conformal probabilistic forecasting, and ranks methods in the same
order.
\item Checked implementations. Where the authors' code exists, we port it, and for most methods we check the port
against that code numerically. Where no code exists, we write the method from the paper and state the departures.
Appendix~\ref{app:methods} gives the check for every method, including those checked only by behaviour tests. These checks found errors and undisclosed steps in open-source packages, in published
papers and in the authors' own code (Section~\ref{sec:checks}).
\item Failures are scored. We score a forecast that is missing, infinite or inverted, and a level that a method
declines, as a failure; we do not drop it. Current practice is different. We found the opposite practice in
\prelim{two} widely used open-source packages and in the code or experiments of \prelim{four} method papers
(Sections~\ref{sec:failures} and~\ref{sec:checks}): cells with no interval are left out of coverage, width and
interval scores; an unbounded interval is stored as a very large finite number, so it passes every check and always
counts as covering; infinite intervals are replaced by a finite bound before scoring, in one case with the errors of
the whole test period; residuals are clipped with limits computed on data that include the test period; and methods
decline short series and are averaged over the rest. Each of these makes a method look better than its intervals are,
and the methods that decline the hardest cases gain most. When failures are dropped instead of scored, the ranking
turns over: \mt{WH\_ACP}, the adaptive method of conformalForecast, moves from \prelim{64th} to \prelim{first}, and the
unclipped ACI and DtACI move from \prelim{63rd} and \prelim{60th} to \prelim{second} and \prelim{third}.
\item A wide evaluation. We specified 104 metric families \cite{manokhin2026metrics,manokhin2026mmtsf} from the forecasting literature,
from the metric sections of the conformal papers and from the backtesting of interval forecasts. With every forecast we store the fourteen raw
quantities that these metrics need, so any of them can be computed later without a rerun
(Section~\ref{sec:evaluation}). Seven readouts rank methods; all other metrics are diagnostics.
\item Implementations as well as methods. The same method gives different answers in different packages. We run split
conformal prediction in four implementations and adaptive conformal inference in three, and we show why the widely
used Nixtla implementations do worse than split conformal prediction on the same residuals (Section~\ref{sec:split}).
\item A stronger split conformal baseline for forecasting. Of the four implementations of split conformal prediction
on the same forecasts and residuals, ours, with an interpolated quantile, has the lowest score: rcWIS 1.000 against
\prelim{2.463} for the exact rank rule and for Nixtla's package and \prelim{5.768} for conformalForecast
(Table~\ref{tab:split}). It always returns a usable interval. We state the exact price of this: its coverage falls
short of nominal by about $(1-2\alpha)/(n+1)$ with $n$ calibration residuals (Section~\ref{sec:design}), and we report
the exact rule beside it. Together with the other methods of this study, this version is being ported to
\href{https://github.com/valeman/pyconformal}{pyconformal}.
\end{enumerate}

The main results are these. Many conformal methods developed for time series over the last five years do not
outperform split (inductive) conformal prediction, which Papadopoulos et al.\ introduced in 2002 for regression on data
that are not time series \cite{papadopoulos2002icm}. A method with no trained model, Conformal Seasonal Pools \cite{manokhin2026csp}, has the
lowest relative weighted interval score, ahead of every online controller and ensemble method. Nearly every method issues intervals that cover less than they promise. The choice of
implementation, and the treatment of the forecasts that a method fails to give, can change the result as much as the
choice of method.

\section{Related work}\label{sec:related}

\paragraph{Conformal prediction for time series.} The methods in this study fall into seven families. The families
differ in how they turn past forecast errors into an interval (Table~\ref{tab:methods}). Most methods wrap a point
forecaster. The online controllers are the largest family, and we divide them by the quantity that they track.

\begin{table}[!t]
\centering
\caption{A taxonomy of conformal forecasting methods. Every method in this study is listed under its name in the
result tables.}\label{tab:methods}
\footnotesize
\renewcommand{\arraystretch}{1.35}
\setlength{\tabcolsep}{5pt}
\begin{tabularx}{\textwidth}{@{}>{\raggedright\arraybackslash}p{2.7cm}>{\raggedright\arraybackslash\leavevmode\color{black!70}}p{4.1cm}>{\raggedright\arraybackslash}X@{}}
\toprule
\rowcolor{famrow}\textbf{Family} & \textcolor{black}{\textbf{How the interval is built}} & \textbf{Methods in this study} \\
\midrule
\textbf{Split and weighted conformal} & Quantile of held-out residuals of a point forecaster, with equal, fixed or decaying weights &
\mt{SplitConformal}, \mt{SplitConformal\_exact} \cite{papadopoulos2007icp,vovk2005algorithmic,lei2018distribution} \textperiodcentered{} \mt{WeightedConformal} \cite{tibshirani2019weighted} \textperiodcentered{}
\mt{NexCP} \cite{barber2023nexcp} \textperiodcentered{} \mt{RollingOriginCP} \cite{halkiewicz2026rocp} \textperiodcentered{} \mt{WH\_SCP}, \mt{WH\_WCP} \cite{wang2026conformalforecast,wang2024acmcp} \textperiodcentered{}
\mt{Nixtla\_Split}, \mt{Nixtla\_NexCP} \cite{nixtla_conformalforecast} \\
\addlinespace
\textbf{Ensemble} & Leave-one-out residuals of a bootstrap ensemble; their quantile, or a quantile regression on them &
\mt{EnbPI\_Ridge}, \mt{EnbPI\_RF} \cite{xu2021enbpi} \textperiodcentered{} \mt{SPCI\_Ridge}, \mt{SPCI\_RF} \cite{xu2023spci} \\
\addlinespace
\multicolumn{3}{@{}l}{\textbf{Online controllers}} \\
\hspace{0.8em}\textit{Level tracking} & Adjust the working miscoverage level after every hit or miss &
\mt{ACI\_EnbPI}$^\dagger$ \cite{gibbs2021adaptive} \textperiodcentered{} \mt{AgACI\_EnbPI} \cite{zaffran2022agaci} \textperiodcentered{} \mt{DtACI}$^\dagger$ \cite{gibbs2024dtaci} \textperiodcentered{}
\mt{ACIBet} \cite{podkopaev2024acibet} \textperiodcentered{} \mt{BCACI}$^\dagger$ \cite{lade2026bcaci} \textperiodcentered{} \mt{BellmanCI} \cite{yang2024bellman} \textperiodcentered{}
\mt{WH\_ACP}$^\dagger$ \cite{wang2026conformalforecast,wang2024acmcp} \textperiodcentered{} \mt{Nixtla\_ACI}, \mt{Nixtla\_AgACI} \cite{nixtla_conformalforecast} \\
\hspace{0.8em}\textit{Radius tracking} & Adjust the interval radius directly, with proportional, integral or error-quantified feedback &
\mt{RCI} \cite{feldman2022rci} \textperiodcentered{} \mt{QuantileTracker}, \mt{ConformalPI} \cite{angelopoulos2023pid} \textperiodcentered{}
\mt{WH\_PID} \cite{wang2026conformalforecast,wang2024acmcp} \textperiodcentered{} \mt{AcMCP} \cite{wang2024acmcp} \textperiodcentered{} \mt{ECI}, \mt{ECI\_cutoff}, \mt{ECI\_integral} \cite{wu2025eci} \textperiodcentered{}
\mt{DDCI} \cite{du2026ddci} \\
\hspace{0.8em}\textit{Online learning} & Treat the threshold as an online learning or optimisation problem &
\mt{SAOCP}, \mt{SFOGD} \cite{bhatnagar2023saocp} \textperiodcentered{} \mt{DecayOCP} \cite{angelopoulos2024decay} \textperiodcentered{}
\mt{LQT\_fixed}, \mt{LQT\_decay} \cite{areces2025lqt} \textperiodcentered{} \mt{UPOCP} \cite{liu2026upocp} \textperiodcentered{} \mt{DriftOCP} \cite{liang2026driftocp} \textperiodcentered{}
\mt{MultiQT}, \mt{MultiQT\_scaled} \cite{ding2025multiqt} \\
\addlinespace
\textbf{Quantile regression} & Conformalise the lower and upper forecasts of a quantile model &
\mt{QuantileRegression} (not conformalised) \textperiodcentered{} \mt{CQR} \cite{romano2019cqr} \textperiodcentered{} \mt{EnCQR} \cite{jensen2022encqr}, \mt{EnsCQR} (a widely copied bootstrap variant) \textperiodcentered{}
\mt{AdaptiveEnbMIMOCQR} \cite{sousa2022aenbmimocqr} \textperiodcentered{} \mt{HQR\_WACI} \cite{sebastian2024hqrwaci} \textperiodcentered{} \mt{CQACP} \cite{yu2026cqacp} \\
\addlinespace
\textbf{Similarity and regime} & Weight past residuals by similarity of state, by distribution or by regime &
\mt{ResCP}, \mt{ResCP\_tuned} \cite{neglia2026rescp} \textperiodcentered{} \mt{KOWCPI} \cite{lee2025kowcpi} \textperiodcentered{} \mt{CPTC} \cite{sun2025cptc} \textperiodcentered{}
\mt{CP\_TSD} \cite{prinzhorn2024cptsd} \\
\addlinespace
\textbf{Seasonal pools} & Pool same-season past values with past forecast errors; no model is trained &
\mt{CSP}, \mt{CSP\_auto}, \mt{CSP\_auto\_acf} \cite{manokhin2026csp} \\
\addlinespace
\textbf{Baselines} & Empirical quantiles of past values or of naive-forecast errors; a probabilistic forecaster &
\mt{NaiveInterval}, \mt{NaiveDiffInterval}, \mt{SeasonalNaiveInterval} \textperiodcentered{} static, rolling and seasonal marginal intervals (\mt{SMCI}, \mt{RMCI}, \mt{SeMCI}: empirical quantiles of all, the last 200, or the same-phase past values) \textperiodcentered{}
\mt{Laplace\_skaters} \cite{cotton_skaters} \\
\bottomrule
\end{tabularx}
\par\smallskip
\begin{minipage}{\textwidth}\footnotesize
\emph{Notes.} $^\dagger$\,Run in two forms: as published, which can issue the whole real line, and with the working
level capped, which cannot and so has no formal guarantee. For \mt{ACI\_EnbPI} and \mt{DtACI} the unsuffixed name is the
capped form and the published form carries \mt{\_unclipped}; for \mt{BCACI} and \mt{WH\_ACP} the unsuffixed name is the
published form and the capped one carries \mt{\_clip}. Capped forms are marked $^\ddagger$ in Table~\ref{tab:ranking}.
\end{minipage}
\end{table}

\paragraph{How the methods have been evaluated.} We read the experimental sections of 14 of the method papers
(Table~\ref{tab:prior}). The pattern is consistent. Each paper uses one to four real datasets (median 3), often a few single series, such as one
electricity-demand series, a few stock prices or the temperature of one city. The largest real-data evaluation is in
the SAOCP paper \cite{bhatnagar2023saocp}: four datasets with 5,111 series from M4 and NN5. Eleven of the 14 papers
report only the 90\% interval; EnbPI adds 80--95\% in one table, Conformal PID uses 80\% for one dataset, and MultiQT
targets 23 or 99 quantile levels. None compares against more than nine rival methods, and
each uses its own forecasters, split and metrics, so results cannot be compared across papers. We also checked every
title that contains ``conformal'' in ICML and NeurIPS 2021--2026, ICLR 2023--2026 and COPA 2023--2025, and found no
study that compares more methods on more datasets.

\begin{table}[t]
\centering
\caption{How conformal forecasting methods have been evaluated by their authors: real datasets, series, interval
levels, number of rival methods, and whether code is linked from the paper. Synthetic data
and non-time-series data (e.g.\ images) are left out. ``Rivals'': methods compared besides the proposed one. ``--'': not stated. $^{*}$80--95\% in one
table. $^{\S}$The paper does not state the number of wind series (SPCI, KOWCPI) or of counties kept after removing
counties with missing values (DtACI, from 3,243). MultiQT is compared with the uncalibrated base forecasts only.}\label{tab:prior}
\vspace{2pt}
\footnotesize
\renewcommand{\arraystretch}{1.2}
\begin{tabularx}{\textwidth}{@{}>{\raggedright\arraybackslash}p{2.9cm}>{\raggedright\arraybackslash}X>{\raggedleft\arraybackslash}p{1.2cm}>{\raggedleft\arraybackslash}p{1.6cm}>{\raggedleft\arraybackslash}p{1.4cm}c@{}}
\toprule
\textbf{Method} & \textbf{Real datasets} & \textbf{Series} & \textbf{Levels} & \textbf{Rivals} & \textbf{Code} \\
\midrule
EnbPI \cite{xu2021enbpi} & Solar radiation, wind, traffic flow & 11+ & 90\%$^{*}$ & 8 & yes \\
ACI \cite{gibbs2021adaptive} & Stock market volatility (12 stocks and indices); 2020 US election night (3,111 counties, one sequence) & 13 & 90\% & 1 & yes \\
AgACI \cite{zaffran2022agaci} & French electricity spot prices & 1 & 90\% & 6 & yes \\
SPCI \cite{xu2023spci} & Wind speed, solar radiation, electricity (+ three stocks) & 5 + wind$^{\S}$ & 90\% & 5 & yes \\
SAOCP \cite{bhatnagar2023saocp} & M4 hourly, daily, weekly; NN5 daily & 5,111 & 90\% & 4 & yes \\
Conformal PID \cite{angelopoulos2023pid} & COVID-19 deaths, electricity demand, stock returns, Delhi temperature & 6 & 80, 90\% & 3 & yes \\
DtACI \cite{gibbs2024dtaci} & Stock market volatility (4 stocks); COVID-19 cases (US counties) & 4 + counties$^{\S}$ & 90\% & 2 & yes \\
ACI by betting \cite{podkopaev2024acibet} & Electricity demand; five stock prices & 6 & 90\% & 3 & -- \\
DecayOCP \cite{angelopoulos2024decay} & Elec2; M4 subsample (appendix) & 3,001 & 90\% & 4 & -- \\
KOWCPI \cite{lee2025kowcpi} & Electricity, solar, wind (+ one stock) & 3 + wind$^{\S}$ & 90\% & 9 & no \\
ECI \cite{wu2025eci} & Two stocks, electricity demand, Delhi temperature & 4 & 90\% & 5 & yes \\
LQT \cite{areces2025lqt} & Three stocks, Delhi temperature, Elec2, ERCOT load & 6 & 90\% & 5 & yes \\
AcMCP \cite{wang2024acmcp} & Victoria electricity demand, eating-out expenditure & 2 & 90\% & 5 & yes \\
MultiQT \cite{ding2025multiqt} & COVID-19 Forecast Hub deaths; ERCOT wind and solar & 1,240 & 23 or 99 levels & 0 & yes \\
\midrule
\textbf{This study} & 158 datasets, eleven sources & 50,143 & 11 levels & 66 compared & \\
\bottomrule
\end{tabularx}
\end{table}

\paragraph{Benchmarks of conformal forecasting methods.} The only benchmark of conformal forecasting methods that we
know of is the study by Sabashvili \cite{sabashvili2026benchmark}. It is small: eight methods (seven conformal methods
and one parametric baseline), one point forecaster (AutoARIMA), one interval level (90\%), one horizon (twelve months)
and one collection of more than 3,000 monthly sales series from several industries. The paper does not release its data, so the study
cannot be reproduced or extended, and its conclusions cannot be carried over to other frequencies, forecasters or
levels.

\paragraph{Forecasting benchmarks.} Large benchmarks of forecasting models, such as the Monash archive
\cite{godahewa2021monash}, GIFT-Eval \cite{aksu2024gifteval}, fev-bench \cite{shchur2025fevbench} and BOOM
\cite{cohen2025boom}, compare forecasting models, more and more often foundation models, under a shared protocol. They
do not compare the calibration layer that turns a point forecast into intervals. We use their data, their scale-free
scores and their aggregation of relative errors by a clipped geometric mean with bootstrap intervals
\cite{aksu2024gifteval,shchur2025fevbench}. We differ from them in one respect that is important here: fev-bench scores
a model that fails on a task as if it had issued the baseline's forecast \cite{shchur2025fevbench}, and we score a
failure as a failure (Section~\ref{sec:evaluation}).

\paragraph{Baselines and earlier audits.} A relative score is only as informative as its reference. Conformal Seasonal
Pools (CSP) \cite{manokhin2026csp} showed that a forecaster with no trained model can beat a learned non-parametric
forecaster, DeepNPTS, developed by Amazon \cite{rangapuram2023deepnpts}, on the datasets on which DeepNPTS was introduced, and argued that
training-free conformal samplers should be mandatory baselines. A companion article for practitioners
\cite{manokhin2026foresight} brought Forecast Value Added, the habit of crediting a point forecaster only once it
beats a naive forecast, to probabilistic forecasting: a probabilistic model earns its complexity only when it beats
a training-free baseline on CRPS and on calibration, so that baseline should be reported beside every probabilistic
model. The paper \emph{Report the Floor} \cite{manokhin2026floor} develops the same point: the performance of a
probabilistic forecaster is relative. A reported gain means something only against a stated reference, and a weak or
missing reference makes a method look better than it is. The paper proposes the simplest conformal interval as that
reference, the last value plus a split-conformal quantile of past absolute errors, with no parameters and no
training, and asks that every learned method report its score against it. In one-step forecasting of 2,217 series
from nine public sources, this floor beat the NPTS baselines and was on a par with simpler learned conformal methods;
only adaptive online and ensemble conformal methods clearly beat it. Recent comparisons almost never include it.
Conformal Expert Pools \cite{manokhin2026cep} replaced the seasonal-naive centre of
CSP with a pool of simple forecasters. On the CSP benchmark of 232 datasets and 24,502 forecast windows, CEP had a
lower CRPS than CSP on 78\% of datasets and a lower scaled interval score (MSIS) on 84\%. On the typical dataset its
CRPS was 14\% lower and its MSIS 23\% lower (paired Wilcoxon test, $p<10^{-22}$), and the coverage of its 95\%
intervals rose from 90.1\% to 92.2\%. CEP also had a lower CRPS than DeepNPTS on 88\% of the datasets.
The \href{https://github.com/valeman/pyconformal}{pyconformal} library and its paper \cite{pyconformal,manokhin2026pyconformalpaper} audited
thirteen conformal packages and found that implementation details often break the guarantee, for example a quantile
taken without the finite-sample correction, or a finite interval where only an infinite one is valid. Two lessons from
this work shape the present study. First, we compare every method with a strong and simple conformal reference on the
same point forecasts, so we report every score relative to split conformal prediction. Second, we check each
implementation against the definition of its method, so we run several implementations of the same method side by
side. The list of candidate methods comes from \href{https://github.com/valeman/awesome-conformal-prediction}{Awesome Conformal Prediction} \cite{manokhin2022awesome}.

\section{Study design}\label{sec:design}

\subsection{Data}

The study uses public datasets from eleven sources (Table~\ref{tab:data}). Six of them come as distributed in the
LOTSA archive \cite{woo2024moirai}: the Monash time series forecasting archive \cite{godahewa2021monash}, LibCity
\cite{wang2023libcity}, BuildingsBench \cite{emami2023buildingsbench}, ProEnFo \cite{wang2023proenfo}, GluonTS
\cite{alexandrov2020gluonts} and other open datasets. The others are TIME \cite{time_benchmark}, fev-bench
\cite{shchur2025fevbench}, GIFT-Eval \cite{aksu2024gifteval}, the Chronos datasets \cite{ansari2024chronos} and the
classic datasets of forecasting textbooks \cite{hyndman2021fpp3}. The frequencies range from four seconds to one year,
and the series have from 26 to 7.4 million points. We exclude synthetic datasets. When a source distributes a dataset at several frequencies or in parts, we run each as a separate
unit. The 158 datasets give 176 units and 50,143 series. We skip series that are empty or constant, or too short to
leave 20 training rows.

\begin{table}[t]
\centering
\caption{Data: datasets with results, the units they are run as, the series scored and the sampling frequencies, by
original source. ``Irregular'': no regular frequency declared.}\label{tab:data}
\small
\begin{tabularx}{\textwidth}{@{}>{\raggedright\arraybackslash}p{4.4cm}rrr>{\raggedright\arraybackslash}X@{}}
\toprule
Source & Datasets & Units & Series & Frequencies \\
\midrule
Monash archive \cite{godahewa2021monash} & 26 & 32 & 11,398 & seconds to yearly (all eight) \\
LibCity \cite{wang2023libcity} & 8 & 8 & 2,111 & minutes, hourly \\
BuildingsBench \cite{emami2023buildingsbench} & 8 & 8 & 822 & hourly \\
ProEnFo \cite{wang2023proenfo} & 10 & 10 & 99 & hourly \\
GluonTS \cite{alexandrov2020gluonts} & 1 & 2 & 524 & hourly, daily \\
Other LOTSA datasets \cite{woo2024moirai} & 8 & 8 & 9,027 & hourly, daily, weekly, monthly \\
TIME \cite{time_benchmark} & 37 & 48 & 2,190 & minutes to quarterly \\
fev-bench \cite{shchur2025fevbench} & 24 & 24 & 21,485 & minutes to yearly \\
GIFT-Eval \cite{aksu2024gifteval} & 7 & 7 & 223 & seconds, minutes \\
Chronos datasets \cite{ansari2024chronos} & 2 & 2 & 16 & hourly, daily \\
Classic textbook datasets \cite{hyndman2021fpp3} & 27 & 27 & 2,248 & minutes to yearly, irregular \\
\midrule
Total & 158 & 176 & 50,143 & four seconds to yearly \\
\bottomrule
\end{tabularx}
\end{table}

\subsection{Protocol}

Every method forecasts one step ahead from a rolling origin. Almost all conformal time-series methods are defined and
evaluated in this setting by their authors. The protocol is the same for every method and every series:
\begin{itemize}
\item The point forecaster sees a window of recent values that covers one season of the series (for example one day of
hourly data), with a minimum length for non-seasonal series and a maximum for long seasons. Short series get a shorter
window, so that enough training rows remain.
\item We hold out the last tenth of each series as the test span. The test span is never shorter than one forecast
horizon of the series' frequency and never longer than twenty horizons, so short series still give a usable test span
and very long series do not dominate the cost. The values just before the test span, at most 5{,}000 of them, form
the training history. Each method fits its point forecaster, and its calibration set if it has one, on this history
only (split-type methods fit on the first half and calibrate on the second). Older values are not used.
\item Every test point gets a forecast from the actual past values: the input window of each row holds the values
revealed before that row. Each method has its own state (a working level, a threshold or a pool of scores), which it
updates in batches of ten. The method issues all ten rows of a batch with the state at the start of the batch. When
the batch is revealed, it applies the ten outcomes one at a time, in order. Most controllers compare each outcome
with the interval issued for it; SAOCP and DtACI step their internal experts as their reference code does, and RCI
compares with its running threshold (Appendix~\ref{app:methods}). Thus the feedback is delayed by up to nine steps.
We chose batches of ten to keep the cost of the run practical: a method is called once per ten rows instead of once
per row. The point forecaster is fitted once,
before the test span. No method sees an outcome before it forecasts it.
\item Each method issues a point forecast and central intervals at eleven levels, from 98\% down to 10\%. Together they
describe the whole predictive distribution.
\item Methods that wrap a point forecaster use the same one: a ridge regression on the input window. Methods that need
their own model use the model of their authors (quantile forests for the quantile-regression family), and CSP uses
its own seasonal centre.
\item Random seeds are fixed for each dataset, series and method, so every run is repeatable.
\item Every method that takes a season as a setting gets the season of the dataset's frequency, by the convention of
the Monash archive \cite{godahewa2021monash} (Appendix~\ref{app:protocol}), with no per-dataset overrides. When the
history holds fewer than two seasons, the method uses no season. A test checks, for each of these methods, that the
period it uses after fitting is the declared one. A method whose published algorithm chooses its own season or
transform keeps that choice, as the automatic forms of CSP do: every method runs as its authors designed it. The
automatic forms of CSP choose from the training history only.
\end{itemize}
Appendix~\ref{app:protocol} gives the exact settings. Rolling-origin evaluation, with an origin that moves through the
test span, is the standard design for out-of-sample tests of forecast accuracy
\cite{tashman2000outofsample,hewamalage2023pitfalls,manokhin2026mmtsf}. Three more rules keep the comparison fair.
\begin{itemize}
\item We score only observed targets. Some datasets are published with gaps: the Monash datasets marked ``with
missing'', traffic and sensor records, and disease surveillance reports. We trim missing values at the start and end
of a series, and we fill interior gaps with the last observed value, a causal rule that uses no later data. Filled
values enter the inputs and the state updates of every method in the same way as observed values, but we never score
a filled value. Filled points are \prelim{1.1\%} of all points; \prelim{44} of the 176 units have at least one, and
\prelim{15} have more than 5\%. Leaving these units out does not change the ranking (Section~\ref{sec:robust}).
\item The batch does not favour any method. Inside a batch of ten, every method sees the values revealed so far, the
simple baselines included. As a check, we also compute every headline score on the first row of each batch only,
where all methods forecast from the same origin. The ranking by rcWIS on these rows agrees with the full
ranking (Spearman correlation \prelim{0.999}; no method moves by more than \prelim{three} places), and so does
the ranking by 95\% interval score (\prelim{0.991}).
\item Every result is traceable. We froze the dataset manifest before the run, with the source revision of every
dataset (the Hugging Face commit, or a checksum for the classic datasets), its frequency, season and series
identifiers. Every forecast row carries the code commit and data revision that produced it. A method counts as
complete on a dataset only when it attempted every series.
\end{itemize}

\subsection{Methods}

Table~\ref{tab:methods} lists the methods by family. Appendix~\ref{app:methods} gives the source, the settings and the
checks of each method. We ran every method with the settings of its authors' experiments. When a method exists in several published forms, we ran each form: split conformal
prediction in four implementations (Section~\ref{sec:split}), and the adaptive conformal inference of Gibbs and
Cand\`es in three (our port, Nixtla's \cite{nixtla_conformalforecast} and conformalForecast's
\cite{wang2026conformalforecast}). When a method can issue an infinite interval and some implementations clip it, we
ran the clipped and the unclipped forms as separate configurations, and we label the clipped form ``no formal
guarantee''.

\paragraph{Conformal Seasonal Pools.} CSP \cite{manokhin2026csp} needs no trained model. For each forecast it samples
from a mixture of two pools. The \emph{seasonal pool} holds past values at the same point of the season (for example
the same hour of the day), with weights that decrease with age. The \emph{residual pool} holds the signed errors of the
seasonal-naive forecast over a recent calibration window, added back to the seasonal-naive forecast. A weight $w$
mixes the two pools. In \mt{CSP}, $w$ is fixed at $0.5$. In the adaptive form, $w$ is lower when the history has fewer
than three seasons, and $w$ is zero, which leaves only the residual pool, when the series has no season.
\mt{CSP\_auto} chooses the season, and whether to work on levels or on differences, from the training history alone.
\mt{CSP\_auto\_acf} also uses the peak of the autocorrelation function as a candidate season. The quantiles of the
mixture give the eleven intervals and the median. CSP does not use the shared ridge forecaster, so its scores combine
two effects: a different centre and a different spread. Section~\ref{sec:results} separates them.

\paragraph{The reference method.} We report every score relative to \mt{SplitConformal}, split (inductive) conformal
prediction \cite{papadopoulos2002icm} on the ridge forecaster. The ridge model is fitted on the first half of the
training rows. Its absolute errors on the second half are the $n$ calibration scores. At level $1-\alpha$ the interval
is the ridge forecast plus or minus the empirical $(1-\alpha)$ quantile of these scores, taken by
\texttt{numpy.quantile} with its default linear interpolation. The model and the scores are fixed before the test span
and do not change during it.

We chose this reference for three reasons. First, every other conformal method claims to improve on it, so a relative
score answers the question that each paper asks. Second, it shares the point forecaster with most methods, so for
those methods the ratio isolates the conformal layer. Third, it always returns a finite interval, so the ratio is
defined on every series.

The third property has a price: the interpolated quantile is not the rank that carries the finite-sample guarantee.
Under exchangeability and with no ties, an interval whose radius is the $j$-th smallest of the $n$ scores contains a
new outcome with probability $j/(n+1)$ \cite{vovk2005algorithmic}. The guarantee needs $j=\lceil (n+1)(1-\alpha)\rceil$,
and when this exceeds $n$ only the whole real line is valid. Linear interpolation instead reads the sorted scores at
position $j' = 1+(n-1)(1-\alpha)$, between the $\lfloor j'\rfloor$-th and the $\lceil j'\rceil$-th smallest. Its
coverage therefore lies between $\lfloor j'\rfloor/(n+1)$ and $\lceil j'\rceil/(n+1)$, close to
$j'/(n+1) = (1-\alpha) - (1-2\alpha)/(n+1)$. For the wide intervals ($\alpha<0.5$) this is short of nominal by about
$(1-2\alpha)/(n+1)$: 4.3 points at 95\% with $n=20$, and less than one point when $n\ge 100$. For the narrow intervals
($\alpha>0.5$) it is slightly above nominal.

We also run the exact rule, as \mt{SplitConformal\_exact}, and report both. It computes the rank with a tolerance of
$10^{-12}$, so that floating-point rounding of $(n+1)(1-\alpha)$ cannot move it one place, the fault that the
pyconformal audit found in other packages \cite{manokhin2026pyconformalpaper}; for our eleven levels it gives the exact
rank for every $n$ up to 20{,}000, checked against rational arithmetic. Does the interpolated reference change the
ranking? On the \prelim{139} units where the exact rule is finite on every series, the two rules give the same relative
WIS (\prelim{0.999}), and the ranking of all methods on those units agrees with the full ranking (Spearman
\prelim{0.89}; the same first method). The two rules differ only on short calibration sets, where the exact rule has no
finite answer.

\paragraph{Which methods are included.} We included every conformal method for time series that meets three
conditions: (i) it was published in a peer-reviewed venue or on arXiv by November 2026; (ii) it issues an interval at a
chosen level for a one-step univariate forecast, or can run in that form; (iii) it has code, or a description complete
enough to implement. Candidates came from \href{https://github.com/valeman/awesome-conformal-prediction}{Awesome Conformal Prediction} \cite{manokhin2022awesome} and from every paper
with ``conformal'' in the title at ICML, NeurIPS, ICLR and COPA. Multi-horizon methods enter in their one-step form, so
we do not test their multi-step parts. We leave out HopCPT \cite{auer2023hopcpt},
because it needs a Hopfield network trained for each dataset and is not a calibration layer on a given forecaster. It
belongs to the similarity family, whose members here (\mt{KOWCPI}, \mt{CP\_TSD}, \mt{ResCP}, \mt{CPTC}) rank between
\prelim{28th} and \prelim{43rd}; several of them refuse series that are too short for their minimum history.

\section{Evaluation design}\label{sec:evaluation}

The evaluation has four parts: what we store, what we measure, which readouts rank methods, and how we treat
failures and aggregation. The design follows established practice in forecast evaluation
\cite{gneiting2007calibration,gneiting2007strictly,hyndman2006mase,hewamalage2023pitfalls,makridakis2020m4,makridakis2022m5u}
and adds what conformal forecasting needs.

\subsection{What is stored}

A new metric must never force a rerun. Thus, for every method, series and test step, we store the
raw quantities from which every metric is computed: the actual value and whether it was observed; the point
forecast; the lower and upper bounds at all eleven levels, with infinite and missing bounds stored exactly as the
method returned them, never clipped or replaced; a 101-quantile grid for the methods that give a full distribution;
the position of the step in its batch; the reference values known at forecast time (the last value and the value one
season back); the in-sample scales of the training span; the base forecaster's point forecast and error for every
method that wraps one; the working level or threshold of every adaptive method at every step; the conformity score
of the realised value; and a task record with status, error text, run time, season used and code commit.

\subsection{What is measured}

From these quantities we specified 104 metric families (Table~\ref{tab:metrics}), following the catalogue and the
selection rules of Manokhin's two forecasting books, \emph{Forecasting Metrics That Don't Lie} \cite{manokhin2026metrics}
and \emph{Mastering Modern Time Series Forecasting} \cite{manokhin2026mmtsf}. They come from four sources. The
first is the standard toolkit of forecast evaluation: calibration and sharpness through the probability integral
transform \cite{gneiting2007calibration}, proper scoring rules \cite{gneiting2007strictly}, scaled errors
\cite{hyndman2006mase} and the competition metrics of M4 and M5 \cite{makridakis2020m4,makridakis2022m5u}. The second
is the backtesting of interval forecasts in finance, which tests whether misses occur at the right rate and
independently of each other \cite{kupiec1995,christoffersen1998interval}. The third is the metric sections of the
conformal papers. From these we took local coverage error and strongly adaptive regret \cite{bhatnagar2023saocp}, the
share of infinite intervals and the width after imputation \cite{zaffran2022agaci,yang2024bellman}, rolling coverage
\cite{wang2024acmcp,wu2025eci} and interval width normalised by the range of the data \cite{sousa2022aenbmimocqr}. The
fourth is measures of the shape of the forecast path. Every family can be computed from the stored outputs; the last
column of Table~\ref{tab:metrics} shows the families that this paper tabulates.

\begin{table}[t]
\centering
\caption{The 104 metric families specified before the run, by group. ``Here'': computed for every method and series
in the tables behind this paper (per level where the metric has one); the others are computable from the stored outputs without rerunning a
method. Only the readouts marked in Section~\ref{sec:headline} rank methods.}\label{tab:metrics}
\footnotesize
\renewcommand{\arraystretch}{1.2}
\begin{tabularx}{\textwidth}{@{}>{\raggedright\arraybackslash}p{2.6cm}r>{\raggedright\arraybackslash}X>{\raggedright\arraybackslash}p{3.6cm}@{}}
\toprule
\textbf{Group} & \textbf{Fam.} & \textbf{Examples} & \textbf{Here} \\
\midrule
Coverage and calibration & 20 & Coverage and its error; lower- and upper-tail miss rates; calibration curve over 22 quantile levels; PIT histogram; rolling and conditional coverage; coverage by lead, season phase and regime; Kupiec and Christoffersen tests; clustering of misses & Coverage, coverage error, both tail-miss rates, at every level \\
Width and sharpness & 6 & Mean and median width, scaled widths, width variability, width at matched coverage, unusable intervals & Mean and median width, scaled width; shares infinite, missing, inverted \\
Interval scores & 5 & Winkler score and its three parts, MSIS, size of misses & Winkler score, MSIS \\
Whole distribution & 9 & Pinball loss at 22 levels, scaled quantile loss, WIS and its parts, CRPS, tail quantile loss, log score & WIS, quantile CRPS \\
Point accuracy & 25 & MAE, RMSE, bias, MASE, RMSSE, WAPE, relative errors, Theil's U, forecast value added, intermittent-demand measures & MAE, RMSE, bias, MASE, RMSSE, sMAPE, MAPE \\
Conformal behaviour & 12 & Path of the working level, long-run coverage error, regret, local coverage error, strongly adaptive regret, path length of the interval, PINAW & -- \\
Shape & 17 & Variance ratio, lag, directional accuracy, error of changes, roughness, asymmetry, growth of width, quantile crossing & -- \\
Cost and failures & 3 & Run time, memory, refusals, failures and timeouts with reasons & Series refused, failed, infinite, missing \\
Comparison & 7 & Geometric-mean ratios, wins, sign tests, ranks, non-dominated methods, regret against the best method per series & rcWIS, win rates, Holm-adjusted sign tests, bootstrap intervals \\
\midrule
Total & 104 & & \\
\bottomrule
\end{tabularx}
\end{table}

\subsection{What ranks methods}\label{sec:headline}

A study with 104 metric families could find a winner for almost any method by a choice of metric. To limit this
risk, only the following readouts rank methods: the weighted interval score over the eleven intervals and the median;
the 95\% scaled interval score (MSIS) \cite{makridakis2020m4}; coverage at 80, 90 and 95\% with both tail-miss rates,
read next to the scores and never folded into them; the scaled width at 95\%; the 1\% and 99\% quantile losses with
their exceedance counts; the share of unusable intervals, by kind; and the same summaries with every series counted
once and with every group of sources counted once. All other metrics are for diagnosis. We compute and report MAPE, sMAPE,
the absolute coverage error and the log score, but they never rank methods, because each rewards a known distortion
or needs a density that most methods do not give.

\paragraph{Why the weighted interval score.} The weighted interval score (WIS) of Bracher et al.\
\cite{bracher2021wis},
\begin{align*}
\mathrm{WIS} &= \frac{1}{K + 1/2}\Big(\tfrac12 |y - \hat m| + \sum_{k=1}^{K} \tfrac{\alpha_k}{2}\,
\mathrm{IS}_{\alpha_k}(\ell_k, u_k; y)\Big),\\
\mathrm{IS}_\alpha(\ell,u;y) &= (u-\ell) + \tfrac{2}{\alpha}(\ell-y)_+ + \tfrac{2}{\alpha}(y-u)_+,
\end{align*}
with $K=11$ central intervals $[\ell_k,u_k]$ at levels $1-\alpha_k$ and median $\hat m$. WIS is a proper scoring
rule \cite{gneiting2007strictly}: a method gets its best expected score when it issues its true quantiles. WIS rewards
sharpness only together with calibration, which is the principle of maximising sharpness subject to calibration
\cite{gneiting2007calibration}. WIS approximates the continuous ranked probability score but needs only the quantiles
that every method in the study issues, so it scores a conformal method that gives intervals and a method that gives a
whole distribution on equal terms. Coverage alone cannot rank methods, because an infinite interval always covers.
Width alone rewards under-coverage. The interval score charges both.

\paragraph{The headline metric: relative conformal WIS.} Series differ in scale by many orders of magnitude, so raw
scores cannot be averaged across them \cite{hyndman2006mase}. The forecasting competitions solve this by scaling. RMSSE,
the accuracy measure of M5, divides the squared error of a method by the in-sample squared error of the naive forecast
\cite{makridakis2022m5a}; the scaled pinball loss of the M5 uncertainty competition \cite{makridakis2022m5u} and MSIS of
M4 \cite{makridakis2020m4} scale quantile and interval scores in the same way; the COVID-19 Forecast Hub reports the
weighted interval score relative to a baseline model \cite{cramer2022covid}; and recent benchmarks report skill
relative to a seasonal-naive forecast, combined by geometric mean \cite{davydenko2013relmae,aksu2024gifteval,shchur2025fevbench}.
Scaling by an in-sample error removes the units, but the score still depends on how hard each series is; division by
the score of a reference method on the same series and steps removes both.

We define the headline metric of this study in the same spirit, the relative conformal weighted interval score
(rcWIS). For a method on a unit it is the mean WIS of the method over the unit's series and steps divided by the mean
WIS of split conformal prediction on the same point forecasts, series and steps. Three choices make it a metric for
conformal forecasting rather than a copy of the competition measures. First, the reference is not a naive forecast but
the simplest conformal method on the same information: a value of 0.8 means that the method's extra machinery lowers
the interval score by 20\%, and a value above one means that it does not pay for itself. Second, the failure rules of
Section~\ref{sec:failrules} are part of the metric: a missing, infinite or inverted forecast, or a declined level, makes
the unit's score non-finite and the unit takes the upper clip. Third, unit ratios are clipped and combined by geometric
mean within groups of sources and then across groups (below), so that no single source or unit decides the result.

\begin{figure}[!htbp]
\centering
\includegraphics[width=0.92\textwidth,height=0.7\textheight,keepaspectratio]{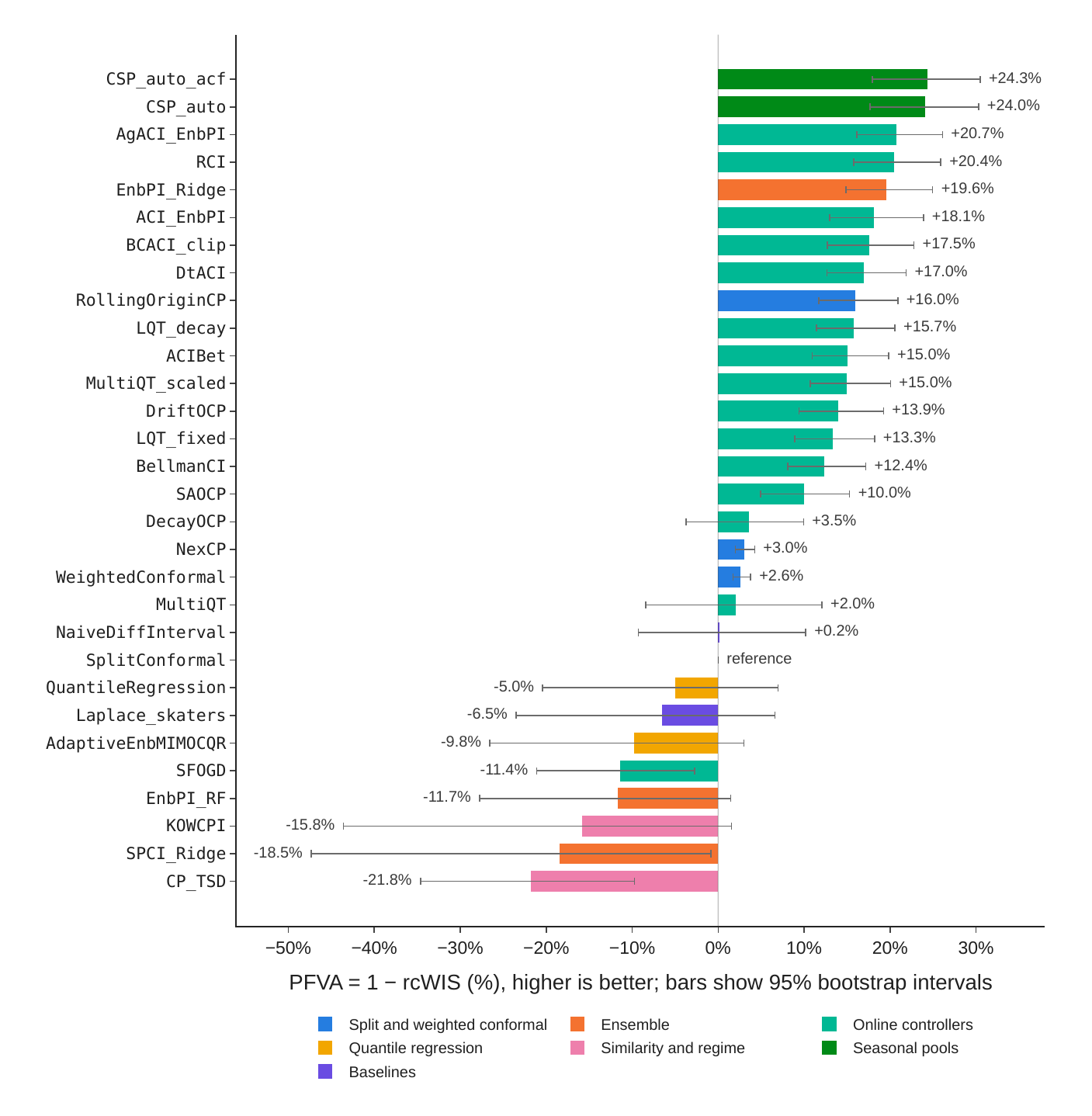}
\caption{Probabilistic forecast value added (PFVA $=1-$rcWIS) of the 30 configurations with the highest PFVA, with
95\% bootstrap intervals, coloured by family (Table~\ref{tab:methods}). \mt{SplitConformal} is the reference (PFVA
$=0$). 176 units, 66 methods.}\label{fig:pfva}
\end{figure}

\paragraph{Probabilistic forecast value added.} We also report the probabilistic forecast value added,
$\mathrm{PFVA} = 1-\mathrm{rcWIS}$: the share by which a method lowers the weighted interval score of split conformal
prediction on the same forecasts. A PFVA of 20\% means that the method's extra machinery lowers the interval score by
a fifth; a negative PFVA means that it raises it. PFVA carries Forecast Value Added, the practice of crediting a step
of a forecasting process only with what it adds over a naive forecast \cite{gilliland2010business}, over to
probabilistic forecasting with conformal methods, as argued for practitioners in \cite{manokhin2026foresight}; for
probabilistic forecasts de Kok proposed the Stochastic Value Added metric \cite{dekok2017quest}. PFVA ranks methods in
exactly the order of rcWIS, and Figure~\ref{fig:pfva} ranks the configurations by it.

\subsection{How scores are aggregated}

For each unit we average the WIS over its series, divide this mean by the reference's mean on the same unit, and clip
the ratio to $[0.01, 100]$. We combine the ratios by geometric mean, first within each of four groups of sources (the
LOTSA sources; TIME; fev-bench with GIFT-Eval and Chronos; the classic datasets) and then across the groups with equal
weight. Each choice has a reason.
\begin{itemize}
\item Ratios are symmetric only on a log scale. A method that is twice as good on one unit and half as good on another
should come out even. The arithmetic mean does not give this, but the geometric mean does. The geometric mean is the
correct summary of normalised results \cite{fleming1986geomean}, and with it the ranking does not depend on the choice
of reference, if no ratio is clipped \cite{shchur2025fevbench}.
\item Clipping stops a unit on which the reference is almost perfect from deciding the whole table. The limits are
those of fev-bench \cite{shchur2025fevbench}. A failed unit takes the upper limit, 100.
\item The sources differ in size by two orders of magnitude, and some publish many closely related datasets. With
equal weights for units, the largest source would decide the ranking. With equal weights for groups, a method must
work across kinds of data to rank high. Related sources are in the same group.
\item The uncertainty intervals are percentile intervals of a bootstrap over units, stratified by group (1{,}000
resamples), as in fev-bench \cite{shchur2025fevbench}. They are marginal 95\% intervals, one per method, with no
adjustment for multiple comparisons. Next to rcWIS we report the share of units on which a method beats
the reference, and pairwise sign tests with Holm adjustment.
\item We also built a composite of mean ranks over three scores, and we did not use it as the headline. Ranks ignore
the size of a win or a loss and change with the set of methods compared. Here they also counted the same information
twice, because the ranks by WIS and by CRPS agree almost perfectly (Spearman \prelim{0.998}). Rank-based tests across
datasets \cite{demsar2006} remain useful as a check.
\end{itemize}

\subsection{How failures are scored}\label{sec:failrules}

A study of this size meets every kind of failed forecast, and the scoring of failures decides rankings
(Section~\ref{sec:failures}). Our rules apply to every method in the same way:
\begin{enumerate}
\item a series that a method refuses or fails on counts as a failure: a miss at every level and no finite score. We do
not leave it out;
\item a missing value at a step is a miss for coverage and makes the series score non-finite;
\item a level that a method declines is a miss for coverage and gets the same score as an infinite interval, so the
series has no finite score, as under rule 4; the count of declined levels is shown next to every figure;
\item an infinite bound gives an infinite interval score, and we report the share of infinite intervals;
\item an inverted interval (lower bound above upper bound) counts as empty: a miss of width zero.
\end{enumerate}
The score of a unit is the mean WIS over its series. Thus one series with a non-finite score makes the score of the
unit non-finite, and the method takes the clipped ratio of 100 on that unit. Under these rules every method is scored
with the same eleven levels. Rule 3 treats a declined level in the same way as an infinite bound, so a method gains
nothing when it declines a level instead of answering with the whole real line. Table~\ref{tab:sens} also gives the
ranking under a softer rule, which computes the WIS of a series from the levels given (their sum divided by their
number plus one half) and counts the declined levels only in coverage and in the single-level scores. Our rules are
stricter than the convention of fev-bench, which replaces the forecast of a failed model with the baseline's
\cite{shchur2025fevbench}. That convention is reasonable for a leaderboard, but it would hide the behaviour that we set
out to measure.

\subsection{How the scorer was checked}

We tested the metric code against hand-computed cases. A script that shares no code with the run reproduced one 95\%
MSIS and one WIS from the raw source files on eighteen series. After the run, an independent implementation of the
scorer recomputed the WIS of all \prelim{3,259,295} series--method pairs of the 65 configurations
scored first, from the stored forecasts. It agreed with the
tables everywhere except on \prelim{31} units with unobserved targets, where it had scored the filled values. A second
pass on those units, with unobserved targets excluded as in the tables, agrees on all \prelim{662,084} comparable pairs
to within $10^{-6}$ relative (largest difference $10^{-15}$), and both passes agree on which series have a non-finite
score. Series with a declined level were left out of the numeric comparison; under rule 3 their score is non-finite.
\mt{AcMCP}, and \mt{WH\_WCP} after its rerun with an infinite bound where the R package returns a missing one, were scored last, one method at a
time with the same metric code. The independent implementation agrees with their tables on all \prelim{42,181}
comparable pairs of their \prelim{100,286} (largest relative difference $10^{-15}$), and on which series have a
non-finite score.

\section{Results}\label{sec:results}

\subsection{Overall ranking}

Table~\ref{tab:ranking} gives the rcWIS of all methods. \prelim{CSP\_auto\_acf (0.757, interval 0.695--0.821)
and CSP\_auto (0.760) are first and second. AgACI\_EnbPI (0.793), RCI (0.796) and EnbPI\_Ridge (0.804) follow.} \prelim{18} configurations have a bootstrap interval entirely below one,
\prelim{8} have an interval that contains one, and \prelim{39} are worse. These are marginal intervals, one per
method, so the counts describe the field and are not 18 separate significant findings.

\begin{table}[p]
\centering
\caption{rcWIS, the WIS relative to SplitConformal (below 1 is better), 95\% bootstrap interval, and coverage at 80, 90
and 95\%. Methods with infinite or missing intervals, or a declined level, on a unit score the clipped ratio 100 there. $^\ddagger$\,Working level
capped: no formal guarantee. Coverage need not rise from 90 to 95\% where a method declines or leaves missing the
outer levels, which count as misses. 176 units, 66 methods.}\label{tab:ranking}
\scriptsize
\renewcommand{\arraystretch}{0.95}
\begin{tabular}{rlrlrrr}
\toprule
 & Method & rcWIS & 95\% interval & Cov.\ 80 & Cov.\ 90 & Cov.\ 95 \\
\midrule
1 & \mt{CSP\_auto\_acf} & 0.757 & 0.695--0.821 & 0.785 & 0.878 & 0.925 \\
2 & \mt{CSP\_auto} & 0.760 & 0.697--0.823 & 0.787 & 0.879 & 0.925 \\
3 & \mt{AgACI\_EnbPI} & 0.793 & 0.739--0.839 & 0.770 & 0.871 & 0.923 \\
4 & \mt{RCI} & 0.796 & 0.741--0.842 & 0.730 & 0.844 & 0.905 \\
5 & \mt{EnbPI\_Ridge} & 0.804 & 0.751--0.851 & 0.749 & 0.855 & 0.914 \\
6 & \mt{ACI\_EnbPI}$^\ddagger$ & 0.819 & 0.761--0.870 & 0.772 & 0.868 & 0.920 \\
7 & \mt{BCACI\_clip}$^\ddagger$ & 0.825 & 0.772--0.873 & 0.788 & 0.882 & 0.928 \\
8 & \mt{DtACI}$^\ddagger$ & 0.830 & 0.781--0.873 & 0.769 & 0.864 & 0.912 \\
9 & \mt{RollingOriginCP} & 0.840 & 0.791--0.883 & 0.749 & 0.839 & 0.883 \\
10 & \mt{LQT\_decay} & 0.843 & 0.794--0.885 & 0.784 & 0.890 & 0.927 \\
11 & \mt{ACIBet} & 0.850 & 0.802--0.891 & 0.715 & 0.814 & 0.867 \\
12 & \mt{MultiQT\_scaled} & 0.850 & 0.799--0.893 & 0.718 & 0.804 & 0.840 \\
13 & \mt{DriftOCP} & 0.861 & 0.808--0.906 & 0.723 & 0.825 & 0.874 \\
14 & \mt{LQT\_fixed} & 0.867 & 0.818--0.911 & 0.777 & 0.879 & 0.917 \\
15 & \mt{BellmanCI} & 0.876 & 0.828--0.919 & 0.708 & 0.787 & 0.817 \\
16 & \mt{SAOCP} & 0.900 & 0.847--0.951 & 0.807 & 0.880 & 0.922 \\
17 & \mt{DecayOCP} & 0.965 & 0.901--1.037 & 0.775 & 0.873 & 0.920 \\
18 & \mt{NexCP} & 0.970 & 0.957--0.980 & 0.760 & 0.860 & 0.914 \\
19 & \mt{WeightedConformal} & 0.974 & 0.962--0.983 & 0.765 & 0.859 & 0.909 \\
20 & \mt{MultiQT} & 0.980 & 0.879--1.084 & 0.716 & 0.800 & 0.838 \\
21 & \mt{NaiveDiffInterval} & 0.998 & 0.898--1.093 & 0.765 & 0.860 & 0.915 \\
22 & \mt{SplitConformal} & 1.000 & 1.000--1.000 & 0.730 & 0.835 & 0.894 \\
23 & \mt{QuantileRegression} & 1.050 & 0.930--1.204 & 0.726 & 0.807 & 0.846 \\
24 & \mt{Laplace\_skaters} & 1.065 & 0.934--1.235 & 0.831 & 0.911 & 0.948 \\
25 & \mt{AdaptiveEnbMIMOCQR} & 1.098 & 0.970--1.266 & 0.724 & 0.820 & 0.874 \\
26 & \mt{SFOGD} & 1.114 & 1.027--1.211 & 0.773 & 0.869 & 0.923 \\
27 & \mt{EnbPI\_RF} & 1.117 & 0.985--1.278 & 0.677 & 0.787 & 0.854 \\
28 & \mt{KOWCPI} & 1.158 & 0.985--1.436 & 0.740 & 0.835 & 0.884 \\
29 & \mt{SPCI\_Ridge} & 1.185 & 1.008--1.473 & 0.701 & 0.804 & 0.859 \\
30 & \mt{CP\_TSD} & 1.218 & 1.097--1.346 & 0.807 & 0.896 & 0.942 \\
31 & \mt{DDCI} & 1.283 & 1.164--1.408 & 0.713 & 0.802 & 0.843 \\
32 & \mt{ECI\_cutoff} & 1.287 & 1.170--1.408 & 0.713 & 0.802 & 0.843 \\
33 & \mt{QuantileTracker} & 1.287 & 1.171--1.409 & 0.713 & 0.802 & 0.843 \\
34 & \mt{ECI\_integral} & 1.292 & 1.175--1.420 & 0.713 & 0.802 & 0.843 \\
35 & \mt{ECI} & 1.294 & 1.177--1.415 & 0.713 & 0.802 & 0.843 \\
36 & \mt{WH\_ACP\_clip}$^\ddagger$ & 1.350 & 1.103--1.693 & 0.735 & 0.821 & 0.860 \\
37 & \mt{ResCP\_tuned} & 1.501 & 1.224--1.884 & 0.575 & 0.684 & 0.747 \\
38 & \mt{ResCP} & 1.576 & 1.285--1.982 & 0.529 & 0.647 & 0.719 \\
39 & \mt{SPCI\_RF} & 1.629 & 1.366--2.057 & 0.643 & 0.747 & 0.805 \\
40 & \mt{CQACP} & 1.651 & 1.348--2.088 & 0.605 & 0.701 & 0.762 \\
41 & \mt{CSP} & 1.696 & 1.446--1.969 & 0.786 & 0.882 & 0.926 \\
42 & \mt{SeasonalNaiveInterval} & 1.710 & 1.486--1.972 & 0.752 & 0.849 & 0.904 \\
43 & \mt{CPTC} & 1.717 & 1.438--2.116 & 0.784 & 0.869 & 0.907 \\
44 & \mt{EnCQR} & 1.759 & 1.495--2.074 & 0.745 & 0.842 & 0.894 \\
45 & \mt{UPOCP} & 1.795 & 1.464--2.222 & 0.733 & 0.839 & 0.899 \\
46 & \mt{EnsCQR} & 1.860 & 1.566--2.216 & 0.721 & 0.820 & 0.877 \\
47 & \mt{CQR} & 2.248 & 1.825--2.857 & 0.705 & 0.792 & 0.838 \\
48 & \mt{SplitConformal\_exact} & 2.463 & 1.907--3.255 & 0.740 & 0.850 & 0.920 \\
49 & \mt{Nixtla\_Split} & 2.463 & 1.907--3.255 & 0.740 & 0.850 & 0.861 \\
50 & \mt{Nixtla\_NexCP} & 2.533 & 1.919--3.449 & 0.771 & 0.856 & 0.881 \\
51 & \mt{RMCI} & 3.129 & 2.635--3.701 & 0.700 & 0.796 & 0.854 \\
52 & \mt{SeMCI} & 3.455 & 2.844--4.192 & 0.653 & 0.743 & 0.790 \\
53 & \mt{WH\_PID} & 3.477 & 2.787--4.410 & 0.711 & 0.801 & 0.846 \\
54 & \mt{AcMCP} & 3.611 & 2.987--4.483 & 0.759 & 0.854 & 0.903 \\
55 & \mt{ConformalPI} & 3.639 & 2.906--4.707 & 0.767 & 0.867 & 0.917 \\
56 & \mt{NaiveInterval} & 3.924 & 3.232--4.746 & 0.680 & 0.782 & 0.845 \\
57 & \mt{SMCI} & 3.989 & 3.288--4.813 & 0.688 & 0.793 & 0.857 \\
58 & \mt{WH\_SCP} & 5.768 & 4.185--8.135 & 0.730 & 0.826 & 0.884 \\
59 & \mt{Nixtla\_AgACI} & 8.438 & 6.178--12.2 & 0.780 & 0.878 & 0.879 \\
60 & \mt{DtACI\_unclipped} & 26.6 & 19.9--36.4 & 0.772 & 0.868 & 0.917 \\
61 & \mt{BCACI} & 44.9 & 34.6--59.4 & 0.794 & 0.898 & 0.950 \\
62 & \mt{HQR\_WACI} & 45.1 & 34.6--58.5 & 0.769 & 0.857 & 0.898 \\
63 & \mt{ACI\_EnbPI\_unclipped} & 48.7 & 36.8--63.6 & 0.780 & 0.881 & 0.932 \\
64 & \mt{WH\_ACP} & 89.9 & 80.2--98.3 & 0.735 & 0.832 & 0.882 \\
65 & \mt{Nixtla\_ACI} & 91.7 & 80.6--100.0 & 0.777 & 0.881 & 0.881 \\
66 & \mt{WH\_WCP} & 100.0 & 100.0--100.0 & 0.741 & 0.838 & 0.890 \\
\bottomrule
\end{tabular}
\end{table}

\paragraph{Where the lead comes from.} The two methods at the top do not wrap the shared ridge forecaster, so part of
their advantage can come from a better centre. The data confirm this. The median of CSP\_auto\_acf is more accurate
than the ridge forecast (relative MASE \prelim{0.750}), by about as much as its whole distribution is better (relative
WIS \prelim{0.757}). The ensemble centre of AgACI\_EnbPI gains less on the point forecast (\prelim{0.812}) than on the
distribution (\prelim{0.793}). Across all methods, the ranking by WIS agrees only loosely with the ranking by point
accuracy (Section~\ref{sec:robust}), so the conformal layer decides most places. At the top, however, a good centre is
worth as much as a good spread, and the overall ranking compares complete forecasting systems. Two pairs in the study
keep the conformal layer fixed and change only the centre. EnbPI scores \prelim{0.804} on a ridge forecaster and
\prelim{1.117} on a random forest; SPCI scores \prelim{1.185} and \prelim{1.629}. Thus the same calibration layer
changes by 30 to 40\% with its forecaster. CSP has no trained model, but its season-aware centre and pool of past
values beat a fitted ridge regression with a calibrated layer on top.

\paragraph{AcMCP.} \mt{AcMCP} \cite{wang2024acmcp} adds an integrator and a scorecaster to quantile tracking. Its
authors designed it for multi-step forecasts; we run its one-step case. It ranks \prelim{54th} of 66 (rcWIS
\prelim{3.611}, interval \prelim{2.99--4.48}) and has a lower WIS than \mt{SplitConformal} on \prelim{20} of the 176
units (\prelim{11\%}). On \prelim{23} units its interval is infinite on some series (\prelim{7,962} series in all), and
these units take the clipped ratio of 100. On the other \prelim{153} units the geometric mean of its ratio to
\mt{SplitConformal} is \prelim{2.42}. Its coverage is \prelim{0.759}, \prelim{0.854} and \prelim{0.903} at 80, 90 and
95\%.

\subsection{Coverage}

Nearly all methods under-cover. \prelim{At the 90\% level, 65 of 66 configurations cover less than 90\% (median 0.84,
interquartile range 0.80--0.87). The top ten cover between 0.839 and 0.890, and SplitConformal covers 0.835.} Short
histories explain much of this. On the \prelim{105} units whose median training length is 1,000 points or more, 90\%
coverage rises to \prelim{0.877} for SplitConformal, \prelim{0.882} for UPOCP, \prelim{0.895} for CSP\_auto\_acf,
\prelim{0.896} for AgACI\_EnbPI and \prelim{0.909} for MultiQT\_scaled. The long-run guarantees of these methods need
long series to take effect. Even on these units, ResCP and CQACP cover only \prelim{0.80}. \prelim{The Laplace
forecaster over-covers (0.831, 0.911 and 0.948 at 80, 90 and 95\%) and ranks 24th: wide intervals that contain the
outcome are not the same as calibrated intervals.}

\subsection{One method, four implementations: split conformal prediction}\label{sec:split}

Split conformal prediction is the simplest conformal method, and every other method claims to improve on it. We ran
it in four ways on the same ridge forecasts and the same calibration residuals (Table~\ref{tab:split}). The four
implementations differ in only two details: how they take the quantile of $n$ calibration residuals, and what they do
when $n$ is too small for the requested level. The exact rule takes the $\lceil (n+1)(1-\alpha)\rceil$-th smallest
residual. This rule keeps the finite-sample guarantee \cite{vovk2005algorithmic,lei2018distribution}, but it needs at
least $1/\alpha - 1$ residuals to give a finite answer: 49 for a 98\% interval and 19 for 95\%. With fewer residuals
it returns the whole real line. Short series are common in forecasting, so this case is not rare: it occurs on about a
third of our series.

\begin{table}[htbp]
\centering
\caption{Split conformal prediction in four implementations, on the same ridge forecasts and residuals. rcWIS
against our reference (below 1 is better), coverage at 95\%, and the series on which the implementation gives no
usable interval at some level. 176 units, 50,143 series.}\label{tab:split}
\footnotesize
\begin{tabularx}{\textwidth}{@{}>{\raggedright\arraybackslash}p{3.3cm}>{\raggedright\arraybackslash}X>{\raggedright\arraybackslash}p{2.5cm}rrr@{}}
\toprule
\textbf{Implementation} & \textbf{Quantile rule} & \textbf{Too few residuals} & \textbf{rcWIS} & \textbf{Cov.\ 95} & \textbf{Series hit} \\
\midrule
\mt{SplitConformal} (ours, reference) & Interpolated empirical quantile & Finite interval & 1.000 & \prelim{0.894} & 0 \\
\mt{SplitConformal\_exact} (ours) & Exact rank rule & Infinite interval & \prelim{2.463} & \prelim{0.920} & \prelim{15,669} \\
\mt{Nixtla\_Split} \cite{nixtla_conformalforecast} & Exact rank rule, one more residual needed & Level refused & \prelim{2.463} & \prelim{0.861} & \prelim{15,710} \\
\mt{WH\_SCP} \cite{wang2026conformalforecast} & Exact rule, infinite score appended & Infinite interval & \prelim{5.768} & \prelim{0.884} & \prelim{35,354} \\
\bottomrule
\end{tabularx}
\end{table}

\paragraph{Why Nixtla's split conformal does worse.} Where Nixtla's \mt{conformalforecast} gives an answer, it gives
the exact rule's interval. On the \prelim{34,386} series where it answers every level and both scores are finite and
positive, its WIS equals our reference's (ratio \prelim{1.0001}). One design choice causes the whole shortfall. When a
series has fewer than $\lceil 1/\alpha\rceil$ calibration residuals (50 at 98\%, 20 at 95\%, one more than the exact
rule needs), the package raises an error for that level and returns no interval. This happens on \prelim{15,710}
series (31\%), almost always at the 98\% and 95\% levels. A user who forecasts short series thus gets no 95\% interval
where the uncertainty is largest. Our rules score these refusals as misses. They lower 95\% coverage from
\prelim{0.894} to \prelim{0.861} and raise the 95\% interval score by \prelim{48\%} (relative MSIS \prelim{1.48}).
Because a declined level gets the score of an infinite interval, the rcWIS of \mt{Nixtla\_Split} equals that of
the exact rule (\prelim{2.463}). The package's own diagnostics do not show this, because they leave cells with no
interval out of coverage and scores (Section~\ref{sec:failures}). The same exact rule, implemented to return an
infinite interval (\mt{SplitConformal\_exact}), covers more at 95\% (\prelim{0.920} against \prelim{0.861}), because an
infinite interval always covers; under our rules the two get the same score. Neither handling is wrong in principle.
A summary that drops the affected cells hides both, and both leave the practitioner without a usable interval.

The Nixtla forecasting libraries that most users meet, StatsForecast and MLForecast \cite{nixtlaverse2026}, compute
conformal intervals in a different way: from the errors of a few cross-validation windows. The audit behind the
\href{https://github.com/valeman/pyconformal}{pyconformal} library \cite{manokhin2026pyconformalpaper} found that with their default of two windows, and a quantile
taken without the finite-sample correction, these intervals cover 63--65\% of outcomes at a 90\% target on 4,000
independent series, and that twenty windows raise this to 86\%. MLForecast can wrap any scikit-learn regressor, the
ridge included, but it calibrates on its own cross-validation windows and not on a held-out part of the training span.
We did not run MLForecast or StatsForecast here. StatsForecast also ships an implementation of Conformal Seasonal Pools.

\paragraph{conformalForecast.} The split conformal method of this R package differs from the others in three ways. It
takes two one-sided quantiles, of the errors and of the negated errors, each at level $1-\alpha/2$. It appends an
infinite score before it takes each quantile, so it needs $2/\alpha - 1$ errors for a finite bound (99 at 98\%, 39 at
95\%, twice what a symmetric interval needs). It calibrates on a rolling window of the latest 100 errors, and it
refuses to run with fewer than 10. Thus its interval is infinite at some level on \prelim{35,354} series (70\%). Where
its interval is finite, it scores \prelim{10\%} better than our reference (\prelim{0.900} on the \prelim{14,772} series
where both scores are finite and positive). We have not measured how much of that gain comes from the asymmetric
margins and how much from the rolling window.

\subsection{Failures, and how software hides them}\label{sec:failures}

\paragraph{How often methods fail.} \prelim{Twenty-four of the 66 configurations fail, refuse or issue infinite
intervals on some series; 42 are clean.} The causes differ.
\begin{itemize}
\item Some methods need more calibration points than a short series has, and they decline the series or its outer
levels: \prelim{12,591} series for the conformalForecast methods and both ResCP variants, \prelim{10,474} for CQR and
HQR\_WACI, and \prelim{14,078} for CQACP. The four Nixtla methods decline the outer levels (\prelim{15,710} series for
the split method).
\item Adaptive methods issue the whole real line when their working level leaves the interval $[0,1]$:
\prelim{Nixtla\_ACI on 173 of
176 units, ACI\_EnbPI\_unclipped on 154, BCACI on 145, DtACI\_unclipped on 133}. The integrator of \mt{AcMCP} is the
tangent of the excess miss count, and it reaches its pole after a run of misses: the bound becomes infinite on
\prelim{7,962} series of \prelim{23} units.
\item Arithmetic on infinite quantities gives NaN bounds: the weighted split conformal method of conformalForecast
returns a missing value where the bound lies between two infinite scores. Our port issues the infinite bound there, so
\mt{WH\_WCP} counts as infinite, not missing.
\item Trackers that move each bound separately can issue a lower bound above the upper bound, and \prelim{seven
trackers stay at zero width when all past scores are equal (2,276 series)}.
\end{itemize}

\paragraph{Intervals that are not nested.} A set of central intervals describes a distribution only if each interval is
inside the next wider one. We checked every stored forecast row of every method on all 176 units (5.5 to 5.9 million
rows per method). Methods that update each bound or each level separately often break this rule. For eleven methods
(\mt{WH\_PID}, \mt{AcMCP}, \mt{ConformalPI}, \mt{SFOGD}, \mt{SPCI\_Ridge}, \mt{DDCI}, \mt{QuantileTracker}, the three \mt{ECI}
variants and \mt{SAOCP}) the intervals are not nested on \prelim{91--99\%} of rows. For \mt{ConformalPI}, the
three \mt{ECI} variants, \mt{QuantileTracker} and \mt{DDCI}, at least one interval is inverted on \prelim{76--85\%} of
rows (\mt{AcMCP} \prelim{71\%}, \mt{WH\_PID} \prelim{63\%}, \mt{DecayOCP} \prelim{41\%}). In contrast, \prelim{24} of the 66 configurations are
nested on every row, among them \mt{SplitConformal}, \mt{WeightedConformal}, \mt{NexCP}, \mt{EnbPI\_Ridge} and
\mt{EnbPI\_RF}, the CSP methods, \mt{MultiQT} and the baselines. Crossing does not decide the ranking. Across methods,
the share of non-nested rows has no relation to rcWIS (Spearman \prelim{0.02}) or to 90\% coverage
(\prelim{$-0.07$}), and the share of inverted rows has only a weak relation to a worse WIS (\prelim{0.21}). Each level of
these trackers can still be calibrated on its own, but their quantiles cross, so no distribution corresponds to them.
We score each interval as given and an inverted interval as empty: its width counts as zero and both exceedance terms
remain, so for an outcome between the crossed bounds, $u_k < y < \ell_k$, the interval score is
$\frac{2}{\alpha_k}(\ell_k - u_k)$. Thus the weighted interval score charges the crossing, and coverage at one level
does not.

\paragraph{How implementations hide failures.} A user of the software does not see these failures, because of choices
in the implementations. We document four mechanisms; Appendix~\ref{app:software} lists every fault in conformal
forecasting software that this study or the audit behind \href{https://github.com/valeman/pyconformal}{pyconformal} \cite{manokhin2026pyconformalpaper} found.
\begin{enumerate}
\item Cells with no interval are left out of coverage and scores. The diagnostics of Nixtla's conformalforecast
(version 0.1.0) exclude every cell with a NaN bound from the coverage average, and they average the Winkler score and
the width with a mean that skips NaN values; the docstring says that this is intended. Thus a method is scored only
where it gave an answer. \prelim{On monash\_m3\_monthly, Nixtla's split conformal method shows a WIS of 469 and 95\%
coverage of 0.925 when scored in this way, against 701 and 0.861 for our split conformal method on the same point
forecasts. Most of the difference comes from the subset of series, not from the method.}
\item A finite number stands in for infinity. The same package writes $10^{300}$, not infinity, when the working level
of adaptive conformal inference falls to zero or below. A check for non-finite values finds nothing, the interval
always counts as covering, and the width and interval scores are very large but ``valid''. \prelim{For its ACI at the
default step size, 29\% of forecast rows have an unbounded interval at one level or more; for its aggregated ACI, 7\%.}
\item Infinite intervals are clipped before scoring. In the code of the AgACI paper, the infinite bounds of the experts
are set to $\pm 1000$ before aggregation. For the tables of interval length, infinite ACI bounds are replaced by the
point forecast plus or minus the largest absolute residual of the whole test period. In the experiments of the AcMCP paper, every
infinite bound of the competing adaptive method is replaced by the point forecast plus or minus the largest past
score. The paper states this, but the released package has no such clip, so the package does not reproduce the
paper's numbers for that method. The clipped method is not the published one and has no guarantee, but it scores much
better: \prelim{DtACI ranks 8th and its unclipped form 60th; BCACI\_clip 7th and BCACI 61st; ACI\_EnbPI 6th and its
unclipped form 63rd.}
\item Missing values are removed by default. The coverage and width functions of the R package conformalForecast always
average with missing values removed, and its interval scores do so by default. The summaries in the code of the paper
do the same; there, the removed cells are the warm-up period and the end of the sample, not failed forecasts. A
benchmark that catches the error of a method on a short series and averages over the rows that exist has the same
effect: the average is over the easier series.
\end{enumerate}
We do not claim intent. The code documents these choices, and each has a stated reason (panels with series of
different lengths, the warm-up of online methods, finite arithmetic). Whatever the reason, the effect is the same:
reported coverage is higher and reported scores are better than the intervals earn, and the methods that decline the
hardest cases gain most.

\paragraph{What changes when failures are scored.} Under our rules, a method that refuses or issues an infinite
interval on a unit has no finite score there, and it ranks last on that unit. To measure the effect of this rule, we
recomputed the ranking in the way of software that skips unanswered cells: if a method has no finite score on a unit,
the unit is left out of that method's average. The order changes greatly. \mt{WH\_ACP}, the adaptive method of
conformalForecast, moves from \prelim{64th} to \prelim{first}; our unclipped ACI on the EnbPI forecaster moves from
\prelim{63rd} to \prelim{second}; unclipped DtACI moves from \prelim{60th} to \prelim{third}. All three often issue
infinite intervals, and this ranking scores them only where they did not. The Spearman correlation between the two
rankings is \prelim{0.43}. Thus a benchmark or a paper that averages over answered cases only would put first the
methods whose intervals are least usable. We recommend that every paper and package report the number of series
refused, the share of infinite intervals and the share of missing values next to coverage and width, and that no
average is taken over answered cases only.

\subsection{Robustness}\label{sec:robust}

\begin{itemize}
\item \prelim{When we drop any one of the four groups of sources, the first two places do not change, and no method of
the top ten moves by more than two places.}
\item \prelim{The ranking by WIS agrees with the ranking by CRPS (Spearman 0.998) and by 95\% MSIS (0.932). It agrees much
less with the ranking by point accuracy of the same methods (MASE, 0.583, ties averaged; 0.632 over the 59
configurations whose centre is not the shared ridge forecast).} Thus the conformal layer, more than the point
forecast, decides the ranking.
\item \prelim{A CSP variant has the lowest rcWIS on hourly, sub-hourly and weekly data and on units with 100 or more
training points. AgACI\_EnbPI has the lowest on daily data and on monthly or longer data. On units with fewer than 100
training points, RCI, AgACI\_EnbPI, EnbPI\_Ridge, ACI\_EnbPI and the CSP variants are within 0.005 of one another.}
\item The ranking does not depend on the clipping bounds or on the weights of units (Table~\ref{tab:sens}). Other bounds,
equal weights for units and equal weights for datasets all keep the same top ten and the same first method, with
Spearman correlations of \prelim{0.998} or more. Weights by number of series change the order more (\prelim{0.76}),
because the few largest datasets then decide it; the first method stays the same. Ratios computed series by series,
so that within a unit every series counts once whatever its scale, keep the same top ten and the same first method
(Spearman \prelim{0.98}). The softer rule for declined levels, which computes the WIS from the levels given, also keeps
the top ten but lifts the Nixtla methods: \mt{Nixtla\_Split} rises from \prelim{48th}, level with
\mt{SplitConformal\_exact}, to \prelim{24th}, and \mt{Nixtla\_NexCP} rises from \prelim{50th} to \prelim{21st}
(Spearman \prelim{0.97}).
\item \prelim{Gaps in the data do not drive the ranking. Without the 44 units that have any filled point, without the
15 units where more than 5\% of points are filled, or without the 31 units with any unobserved test target, the
Spearman correlation with the full ranking is 0.998 in each case, the first ten methods are the same, CSP\_auto\_acf is
first and no method moves by more than five places. Without rideshare\_with\_missing alone, the unit with the fewest
observed test targets (7.4\%), no method moves by more than one place.}
\item The overall ranking compares complete forecasting systems. Within groups of configurations that share the same
centre (identical point accuracy), the order is: \prelim{on the ensemble centre of EnbPI (5 configurations),
AgACI\_EnbPI 0.793, RCI 0.796, EnbPI\_Ridge 0.804, ACI\_EnbPI 0.819; on the largest shared centre (21 configurations),
BCACI\_clip 0.825, DtACI 0.830, RollingOriginCP 0.840, LQT\_decay 0.843, with SAOCP 0.900 ninth, the trackers
DDCI, the ECI variants and QuantileTracker at 1.28--1.29, and AcMCP 3.611; on the ridge centre of the reference (7 configurations),
WeightedConformal 0.974 ahead of SplitConformal 1.000.}
\item \prelim{When we rerun the bootstrap ensemble methods with other seeds, their unit WIS changes by 1--2\%.}
\item \prelim{Five methods, rerun from scratch on three datasets, reproduce the stored scores to $10^{-7}$}, and the
independent recomputation of the series scores agrees with the tables (Section~\ref{sec:evaluation}). Every method
passes a leakage test that changes the future outcomes and checks that no earlier forecast changes \prelim{(89 method
settings)}.
\end{itemize}

\begin{table}[t]
\centering
\caption{Sensitivity of the ranking to aggregation choices, against the headline ranking (clip $[0.01,100]$, four
groups weighted equally, declined levels scored like infinite intervals). 176 units, 66 methods.}\label{tab:sens}
\footnotesize
\begin{tabularx}{\textwidth}{@{}>{\raggedright\arraybackslash}Xrrrl@{}}
\toprule
\textbf{Variant} & \textbf{Spearman} & \textbf{Top-10 kept} & \textbf{Largest move} & \textbf{First} \\
\midrule
Clip $[0.02, 50]$ & \prelim{0.998} & 10 & \prelim{5} & \mt{CSP\_auto\_acf} \\
Clip $[0.005, 200]$ & \prelim{0.999} & 10 & \prelim{3} & \mt{CSP\_auto\_acf} \\
Units weighted equally & \prelim{0.998} & 10 & \prelim{5} & \mt{CSP\_auto\_acf} \\
Datasets weighted equally & \prelim{0.999} & 10 & \prelim{5} & \mt{CSP\_auto\_acf} \\
Units weighted by number of series & \prelim{0.756} & 5 & \prelim{34} & \mt{CSP\_auto\_acf} \\
Only units where the exact split rule is finite (139) & \prelim{0.886} & 9 & \prelim{30} & \mt{CSP\_auto\_acf} \\
Declined levels: WIS from the levels given (softer rule) & \prelim{0.968} & 10 & \prelim{29} & \mt{CSP\_auto\_acf} \\
Series-level ratios, each series once within its unit & \prelim{0.979} & 10 & \prelim{17} & \mt{CSP\_auto\_acf} \\
Failures dropped instead of scored & \prelim{0.432} & 6 & \prelim{63} & \mt{WH\_ACP} \\
\bottomrule
\end{tabularx}
\end{table}

\subsection{Errors found in packages, papers and authors' code}\label{sec:checks}

We ported each method from its paper and checked the port against the authors' code, number by number. These checks
found problems in packages, in papers and in authors' code.

\paragraph{Open-source packages.}
\begin{itemize}
\item Nixtla's conformalforecast (0.1.0) stores unbounded intervals as $\pm 10^{300}$, so they pass every check for
non-finite values and always count as covering. It excludes cells with no interval from coverage, width and Winkler
score, and it refuses outer levels on short calibration sets (Section~\ref{sec:failures}).
\item In conformalForecast (R), the adaptive method returns infinite intervals with the paper's own tuned setting
\prelim{(24--45\% of intervals on the paper's AR(2) example)}, and the package does not contain the clip that the paper
uses. Its weighted split conformal method returns a missing value where the bound lies between two infinite scores.
\end{itemize}

\paragraph{Papers.}
\begin{itemize}
\item ResCP \cite{neglia2026rescp}: on the Beijing data, the released pipeline clips every residual to its 0.5\% and
99.5\% quantiles, computed over a table that includes the test period, and rebuilds the test point forecast from the
clipped residuals. Thus test outcomes enter the forecast. The paper does not mention this step. \prelim{On the authors'
saved residuals, the step lowers the Winkler score of a split conformal interval by about 7\% at the 90\% level and
10\% at 95\%, with coverage unchanged.} We did not rerun ResCP's own published numbers. Even with the step, ResCP is
not the best method on that dataset in the paper's table.
\item \mt{BCACI} \cite{lade2026bcaci}: after a run of misses, the working miscoverage level $\alpha_t$ falls below zero,
so the requested quantile level $1-\alpha_t$ is above one. The paper does not define this case, and its coverage proof
assumes that it does not occur. Read literally, the method gives the whole real line \prelim{on 29\% of steps at the
98\% level}; with a cap, it has no guarantee. The code linked from the paper is not public.
\item CQACP \cite{yu2026cqacp}: the code promised in the paper is not public. UPOCP \cite{liu2026upocp} and DriftOCP
\cite{liang2026driftocp} have no published code. We wrote these three methods from their papers
(Appendix~\ref{app:methods}).
\end{itemize}

\paragraph{Authors' own code.}
\begin{itemize}
\item AgACI \cite{zaffran2022agaci}: the code replaces infinite bounds before aggregation and before the length tables;
for the length tables it uses the largest residual of the whole test period (see above).
\item The quantile and error-quantified trackers: \prelim{seven trackers stay at zero width when all past scores are
equal, which is the step-size rule of their reference implementations (2,276 series in 14 units).}
\item EnsCQR: the widely copied bootstrap variant is not the algorithm of the EnCQR paper \cite{jensen2022encqr}. We
run both and give them different names.
\end{itemize}

None of this shows intent, and the authors disclose several of these choices. The practical consequence is that the
published number, the released code and the method in the paper are often three different things. Only a
like-for-like rerun, with failures scored, shows which method works.

\section{Discussion}

\paragraph{Split conformal prediction is a hard floor.} Split (inductive) conformal prediction was introduced in 2002 for
regression on data that are not time series \cite{papadopoulos2002icm}. Most conformal methods for time series,
developed over the last five years, are presented as improvements on it. Many of them are not. On the same series and test steps, \prelim{21} of the \prelim{65} other configurations have a
lower rcWIS and \prelim{44} have a higher one. When we count only differences whose marginal bootstrap interval
excludes one, \prelim{18} are better and \prelim{39} are worse. The worse group includes recent methods from the main venues, among them SPCI, the ECI
variants, conformal PID control, AcMCP, CPTC, ResCP, DDCI, CQACP and UPOCP. If a
method paper does not report split conformal prediction on its own forecasts, with failures scored, its readers cannot
tell on which side of that line the method falls. The paper \emph{Report the Floor} \cite{manokhin2026floor} makes this argument; here
it holds across 66 configurations.

\paragraph{The centre matters as much as the spread.} The online controllers that wrap the same ensemble or ridge
centre share its point accuracy (relative MASE \prelim{0.81--0.85}), and among them the controller decides the place:
\mt{DtACI} scores \prelim{0.830}, and \mt{QuantileTracker} and the \mt{ECI} variants score \prelim{1.29}, on centres of
the same accuracy. But the two leaders also have the best centres. The quantile-regression family shows the opposite
case. The quantile models of \mt{CQR}, \mt{EnCQR}, \mt{EnsCQR}, \mt{CQACP} and \mt{HQR\_WACI} are fitted on short
training spans and give poor medians (relative MASE \prelim{1.7--2.6}), and no conformal correction recovers from that;
\mt{CQR} ranks \prelim{47th}. A benchmark that fixes the point forecaster, as ours does for the methods that allow it,
isolates the conformal layer. A practitioner who chooses a method chooses both the centre and the spread.

\paragraph{Choosing the season gives a larger gain than refining the interval.} The seasonal pools with the declared
season and a fixed mixing weight (\mt{CSP}) score \prelim{1.70}. When the method chooses the season, and whether to
work on levels or differences, from the training history (\mt{CSP\_auto}), the score falls to \prelim{0.76}. This is
the largest gain from one design choice in the study. The calendar season of a dataset's frequency is often not the
season of its series, and the frequency convention of every large benchmark, ours included, ignores this.

\paragraph{Guarantees need long series.} The long-run guarantees of the online controllers hold as the number of steps
grows. On series with at least 1,000 training points, the best controllers reach nominal 90\% coverage. On the short
series that dominate many collections, no method covers as promised, and a method that refuses to answer there avoids
the problem without solving it.

\paragraph{What papers and packages should report.} Our results suggest a short reporting standard for conformal
forecasting: (i) split conformal prediction on the same point forecasts as a baseline; (ii) coverage with both tail-miss
rates next to an interval score, never coverage alone; (iii) the number of series refused, the share of infinite,
missing and inverted intervals, and whether the intervals are nested; (iv) averages over all cells, with failures
counted, never over the answered cells only; (v) the implementation and its version, because the same method in two
implementations can differ by a factor of two or more in score.

\section{Limitations}

\begin{itemize}
\item The study is one step ahead only. Multi-step conformal methods need a separate study.
\item One point forecaster. A ridge regression on lags keeps the conformal layer as the only difference between the
methods that wrap it, but the ranking can change with a stronger forecaster. The ridge is fitted on unscaled lags with
a fixed penalty; standardised lags would change the reference and every method that wraps it.
\item A shared forecaster is a disadvantage for methods that learn the centre and the spread together, especially the
quantile-regression family, whose quantile models are fitted on the same short training spans.
\item Methods update after every batch of ten test points, not after every point, to keep the cost of 66
configurations on 50,143 series practical. This is delayed feedback, not the step-by-step online setting of most
method papers. The matched-origin check shows that the batches do not reorder methods, but online controllers can
possibly do better with updates at every step. We did not measure this.
\item The long-run guarantees of online methods are stated over the number of online steps, and our test spans are short
(often one or two batches on short series). Section~\ref{sec:results} stratifies by training length, which correlates
with the test span but is not the same.
\item The failure rules are strict on purpose: one non-finite series gives its unit the clipped ratio of 100.
Table~\ref{tab:sens} shows the effect of the main alternatives.
\item We use the settings of the authors; a method that needs tuning can do better when tuned.
\item We wrote some methods from the paper because no code was published. Appendix~\ref{app:methods} states their
departures.
\end{itemize}

\section{Conclusion}

We compared 33 published conformal forecasting methods in 58 configurations, and eight baselines
(\prelim{66} configurations in total), on 50,143 series under one protocol. We kept every forecast and scored every
failure. CSP ranks first. The study also gives clear answers to three other
questions. Split conformal prediction is a demanding baseline that most methods do
not beat. Nearly every method under-covers, mostly on short series. The published score of a method depends strongly
on choices outside the method: the implementation, the treatment of short calibration sets and infinite intervals, and
whether failures are counted. A training-free method, Conformal Seasonal Pools, is at the top. Progress will be faster
if every new method is reported against split conformal prediction on the same forecasts, with its failures in the
table. Now that this study is complete, we are porting all the conformal forecasting methods it covers to
\href{https://github.com/valeman/pyconformal}{pyconformal} \cite{pyconformal}, which is designed as a validated
one-stop library for conformal prediction.

\section*{Data and code availability}
All datasets are public (Table~\ref{tab:data}). The conformal forecasting methods of this study are being ported to
\href{https://github.com/valeman/pyconformal}{pyconformal} (documentation: \url{https://valeman.github.io/pyconformal/}).

\section*{Author contributions}
The order of authors follows their contributions. Valery Manokhin initiated the project, conceived its ideas and
designed the methodology. Bek-Myrza Nurmatov, Prajwal Sreenivas and Lichen Liang ran experiments and validated the
implementations of the methods.

\appendix
\section{Protocol settings}\label{app:protocol}
For a series of length $n$ (after trimming) with frequency $f$, the horizon $H$ and season $m$ follow from $f$:

\begin{center}\footnotesize
\begin{tabular}{lrr@{\qquad}lrr}
\toprule
Frequency & $H$ & $m$ & Frequency & $H$ & $m$ \\
\midrule
Yearly & 6 & 1 & Hourly & 48 & 24 \\
Quarterly & 8 & 4 & 30 minutes & 48 & 48 \\
Monthly & 12 & 12 & 15 minutes & 48 & 96 \\
Weekly & 8 & 52 & 10 minutes & 48 & 144 \\
Daily & 30 & 7 & 5 minutes & 48 & 288 \\
Business daily & 30 & 5 & 1 minute & 48 & 1440 \\
Seconds & 60 & 1 & No calendar frequency & 30 & 1 \\
\bottomrule
\end{tabular}
\end{center}
Other multiples follow the same rule ($k$ minutes: $m = 1440/k$; $k$ hours: $m = 24/k$; $k$ weeks: $m = 52/k$). The
input window has $L=\min(\max(m,7),48)$ lagged values ($L=24$ when $m=1$), cut to $\max(2,\lfloor n/5\rfloor)$ on short
series; $L$ uses the declared $m$, not the fallback. The test span is the last $T=\min(\max(H,\mathrm{round}(0.1\,n)),20H)$
points (round half to even); training uses up to 5{,}000 points before it and needs at least 20 training rows. The
eleven central intervals have levels 98, 95, 90, 80, 70, 60, 50, 40, 30, 20 and 10\%. Split-type methods fit the point
forecaster on the first half of the training rows and calibrate on the second half. The
reference takes \texttt{numpy.quantile} (linear interpolation, Hyndman--Fan type 7) of the absolute calibration
residuals at the nominal level $1-\alpha$. The point forecaster is a ridge regression with penalty 1
(scikit-learn's default) on unscaled lags. The LOTSA group of sources is the first six rows of Table~\ref{tab:data}
(the Monash archive, LibCity, BuildingsBench, ProEnFo, GluonTS and the other LOTSA datasets). Seeds are a hash of
the dataset, series and method names.

\section{Methods: sources, settings and checks}\label{app:methods}
Table~\ref{tab:appmethods} gives, for every configuration in the ranking, where our code comes from, how it was
checked and the settings used. ``Port'' means our code follows the authors' released code line by line; ``from the
paper'' means no authors' code was available. ``Equal'' means that on the same inputs our code gives the same
numbers as the authors' code, to the stated largest difference. Unless stated otherwise, the point forecaster is the
ridge regression of Appendix~\ref{app:protocol}, forecasts are issued in batches of 10 steps, and the controller state is
the one in force at the start of the batch.

Several methods take their conformal correction as \texttt{numpy.quantile} of the scores at level
$\min\{1,\lceil (n+1)(1-\alpha)\rceil/n\}$: \mt{CQR}, \mt{EnsCQR}, the correction of \mt{SPCI} and \mt{KOWCPI}, the
starting radius of \mt{RCI}, \mt{SMCI}, \mt{RMCI}, \mt{SeMCI} and \mt{CP\_TSD}. Linear interpolation at that level falls
between the exact rank and the next one, so these intervals are at most one order statistic wider than the exact rule.
When the rank exceeds $n$ the level is capped at one and the interval is the largest score: finite, and without the
guarantee, as in the capped forms of Table~\ref{tab:methods}. In the runs reported here the rank was computed without
the rounding tolerance of \mt{SplitConformal\_exact}. For our eleven levels rounding moved the rank only at the 30\% level, when $n+1$ is a
multiple of ten; for the two-sided rules of \mt{SMCI}, \mt{RMCI} and \mt{SeMCI} it moved the upper rank at the 10\%
level and the lower rank at the 30\% level for a few calibration sizes. In every case the interval became slightly
wider, never narrower. The code now applies the tolerance in all these methods.

{\footnotesize
\renewcommand{\arraystretch}{1.25}
\setlength{\tabcolsep}{4pt}
\begin{longtable}{@{}>{\raggedright\arraybackslash}p{2.7cm}>{\raggedright\arraybackslash}p{3.7cm}>{\raggedright\arraybackslash}p{3.3cm}>{\raggedright\arraybackslash}p{5.3cm}@{}}
\caption{Methods: source of the code, check and settings.}\label{tab:appmethods}\\
\toprule
\textbf{Configuration} & \textbf{Source of our code} & \textbf{Check} & \textbf{Settings and departures} \\
\midrule
\endfirsthead
\toprule
\textbf{Configuration} & \textbf{Source of our code} & \textbf{Check} & \textbf{Settings and departures} \\
\midrule
\endhead
\bottomrule
\endfoot
\multicolumn{4}{@{}l}{\textit{Split and weighted conformal}}\\
\mt{SplitConformal} & Own, from \cite{papadopoulos2002icm,papadopoulos2007icp} & Behaviour tests; compared with three other implementations (Section~\ref{sec:split}) & Ridge fitted on the first half of the training rows, absolute residuals of the second half; type-7 quantile at level $1-\alpha$, always finite \\
\mt{SplitConformal\_\allowbreak exact} & As above & As above & The conformal quantile: the residual of rank $\lceil (n+1)(1-\alpha)\rceil$; the whole line when that rank exceeds $n$ \\
\mt{WeightedConformal} & Own, from \cite{tibshirani2019weighted} & Behaviour tests & Residual weights decay by 0.95 per step of age \\
\mt{NexCP} & Own, from the paper \cite{barber2023nexcp} & Behaviour tests & Fixed weights decaying by 0.99 per step of age; sliding calibration window \\
\mt{RollingOriginCP} & From the paper (Algorithm~1) \cite{halkiewicz2026rocp} & Against a transcription of the algorithm & Window of recent errors chosen by Winkler cross-validation \\
\mt{WH\_SCP}, \mt{WH\_WCP} & Port of \texttt{R/scp.R} of conformalForecast, commit 5dc9cc3 \cite{wang2026conformalforecast} & Equal to the R package run in R 4.3.3 on 60 error series (251,772 bounds; $2.3\times10^{-14}$) & The package vignette's settings: two one-sided margins, rolling window of 100 errors; \mt{WH\_WCP} weights $0.99^{\text{age}}$ with type-7 quantiles on Kish's effective sample size; where the package computes $\infty-\infty$ between two infinite scores and returns a missing bound, \mt{WH\_WCP} issues the infinite bound \\
\mt{Nixtla\_Split}, \mt{Nixtla\_NexCP} & Nixtla's conformalforecast 0.1.0 \cite{nixtla_conformalforecast}, called on our point forecasts & The library itself & Library defaults; the calibration forecasts and online updates come from our ridge \\
\addlinespace
\multicolumn{4}{@{}l}{\textit{Ensemble}}\\
\mt{EnbPI\_Ridge}, \mt{EnbPI\_RF} & Own, following the authors' code \cite{xu2021enbpi} & Equal to \href{https://github.com/hamrel-cxu/EnbPI}{\nolinkurl{hamrel-cxu/EnbPI}} 60cd5b7 on 132 cases with the same bootstrap samples ($3.6\times10^{-15}$) & 30 ridge models, or 20 random forests of 30 trees; out-of-bag centre; another random generator for the bootstrap samples \\
\mt{SPCI\_Ridge}, \mt{SPCI\_RF} & Own, following \href{https://github.com/hamrel-cxu/SPCI-code}{\nolinkurl{hamrel-cxu/SPCI-code}} \cite{xu2023spci} & Behaviour tests & 20 bootstrap models; quantile forest of 5 trees weighting all leaf samples, refitted every 1,000 steps \\
\addlinespace
\multicolumn{4}{@{}l}{\textit{Online controllers: level tracking}}\\
\mt{ACI\_EnbPI}, \mt{ACI\_EnbPI\_\allowbreak unclipped} & Own, on EnbPI scores \cite{gibbs2021adaptive} & Equal to \href{https://github.com/mzaffran/AdaptiveConformalPredictionsTimeSeries}{\nolinkurl{mzaffran/AdaptiveConformalPredictionsTimeSeries}} 131656f on 130,500 steps (difference 0) & $\gamma=0.05$; neither paper pairs ACI with EnbPI. Capped form: working level held in $[10^{-4},1-10^{-4}]$; unclipped form: the authors' rule \\
\mt{AgACI\_EnbPI} & Own, on EnbPI scores \cite{zaffran2022agaci} & Experts and BOA equal to the authors' code and opera 24070db ($5\times10^{-14}$, 600 steps) & The authors' grid of 30 step sizes, aggregated by BOA; working level capped as above \\
\mt{DtACI}, \mt{DtACI\_unclipped} & Port of \texttt{FACI} in \href{https://github.com/salesforce/online_conformal}{\nolinkurl{salesforce/online_conformal}} \cite{gibbs2024dtaci} & Equal to the reference on a fixed score stream ($10^{-10}$) & Reference defaults; capped form: working level held in $[0,1]$; unclipped form: the reference rule \\
\mt{ACIBet} & From the paper (Algorithm~1, KT betting) \cite{podkopaev2024acibet} & Against a transcription of the algorithm & Starting wealth scaled by the mean calibration score, so that the result does not depend on the unit of the data \\
\mt{BCACI}, \mt{BCACI\_clip} & From the paper (Algorithm~1) \cite{lade2026bcaci} & Against a transcription of the algorithm & The paper's rule issues the whole line when the working level leaves the feasible range; \mt{BCACI\_clip} holds the level in $[10^{-4},1-10^{-4}]$ and issues the largest past error instead, without a guarantee \\
\mt{BellmanCI} & Dynamic programme ported from \href{https://github.com/ZitongYang/Bellman-Conformal-Inference}{\nolinkurl{ZitongYang/Bellman-Conformal-Inference}} \cite{yang2024bellman} & Programme equal to the reference on 20 cases & 200 bins; nested sets are residual-quantile intervals \\
\mt{WH\_ACP}, \mt{WH\_ACP\_clip} & Port of \texttt{R/acp.R} of conformalForecast, commit 5dc9cc3 \cite{wang2026conformalforecast} & Equal to the R package, as for \mt{WH\_SCP} & $\gamma=0.005$, one working level per side; \mt{WH\_ACP\_clip} replaces an infinite bound by the point forecast plus the largest score of that side seen so far, the rule of the authors' paper experiments \\
\mt{Nixtla\_ACI}, \mt{Nixtla\_AgACI} & Nixtla's conformalforecast 0.1.0 \cite{nixtla_conformalforecast} & The library itself & Library defaults \\
\addlinespace
\multicolumn{4}{@{}l}{\textit{Online controllers: radius tracking}}\\
\mt{RCI} & Own, from the authors' recursion \cite{feldman2022rci} & Recursion equal to the authors' class \texttt{RCIInYScale} on 34,400 steps (difference 0) & The plain variant on the ridge point forecast; the radius starts at the training-residual quantile; step 0.05 times the mean absolute training residual; radius kept non-negative; inside a batch each outcome is compared with the running radius, not the one issued \\
\mt{QuantileTracker}, \mt{ConformalPI} & Port of \href{https://github.com/aangelopoulos/conformal-time-series}{\nolinkurl{aangelopoulos/conformal-time-series}} \cite{angelopoulos2023pid} & Equal to the reference on a fixed score stream ($10^{-10}$) & Quantile tracker (P) and P with integrator; step 0.1; integrator constants as the defaults of conformalForecast \\
\mt{WH\_PID} & Port of \texttt{R/pid.R} of conformalForecast \cite{wang2026conformalforecast} & Equal to the R package, as for \mt{WH\_SCP} & Integrator, no scorecaster. $K_I$ is the largest calibration error, not taken from the whole series; no move at the first error \\
\mt{AcMCP} & Port of \texttt{acmcp()} of conformalForecast, horizon 1 \cite{wang2024acmcp,wang2026conformalforecast} & Equal to a line-by-line transcription of the package's horizon-1 branch on 400 errors & Separate lower and upper trackers on the signed error; learning rate 0.1 times the range of past errors; integrator saturated by a tangent, with $C_{\text{sat}}$ from $T_g$ equal to the expected number of steps and $\delta=0.01$, and $K_I$ the largest absolute calibration error; scorecaster the mean of past errors after ten errors, the horizon-1 case of the package \\
\mt{ECI}, \mt{ECI\_cutoff}, \mt{ECI\_integral} & Port of \href{https://github.com/creator-xi/Error-quantified-Conformal-Inference}{\nolinkurl{creator-xi/Error-quantified-Conformal-Inference}} \cite{wu2025eci} & Equal to the reference on a fixed score stream ($10^{-10}$) & The three variants of the paper, reference defaults \\
\mt{DDCI} & Port of \texttt{DDCI()}, \href{https://github.com/sdu1998/DDCI}{\nolinkurl{sdu1998/DDCI}} ffb4e2a \cite{du2026ddci} & Equal on 40 score series (36,846 values; $3\times10^{-14}$) & Authors' defaults \\
\addlinespace
\multicolumn{4}{@{}l}{\textit{Online controllers: online learning}}\\
\mt{SAOCP}, \mt{SFOGD} & Port of \href{https://github.com/salesforce/online_conformal}{\nolinkurl{salesforce/online_conformal}} \cite{bhatnagar2023saocp} & Equal to the reference on a fixed score stream ($10^{-10}$) & Reference defaults. \mt{SAOCP}: while all scores are zero, a zero score only advances the clock (the reference returns NaN) \\
\mt{DecayOCP} & Own implementation of \texttt{get\_online\_quantile}, commit d4d7894 \cite{angelopoulos2024decay} & Equal to the authors' function on 240 runs (difference 0) & Step $c\,t^{-0.6}$ with $c$ the largest calibration score; the authors use $c=1$ on data scaled to $[0,1]$ \\
\mt{LQT\_fixed}, \mt{LQT\_decay} & Own implementation of conformalopt 0.1.0 \cite{areces2025lqt} & Equal to the package on 144 cases (same settings chosen; $1.6\times10^{-15}$) & Linear tracker; step, order and bias chosen on validation scores from the authors' grid, with the paper's coverage rule \\
\mt{UPOCP} & From the paper (Algorithm~1) \cite{liu2026upocp} & Against the closed form of the wealth & Scores divided by the largest calibration score and the radius multiplied back, so that the result does not depend on the unit \\
\mt{DriftOCP} & From the paper (Algorithms~1 and~2) \cite{liang2026driftocp} & Against a second implementation written from the pseudocode & The paper's experimental settings: $\sigma=4$, no test before 10 steps \\
\mt{MultiQT}, \mt{MultiQT\_scaled} & Port of \texttt{multiQT()}, \href{https://github.com/tiffanyding/multiQT}{\nolinkurl{tiffanyding/multiQT}} 3300f75 \cite{ding2025multiqt} & Equal on 40 series ($3.8\times10^{-15}$) & Learning rate ``adaptive+''. \mt{MultiQT\_scaled} runs the same algorithm on the series divided by its mean absolute one-step change, so that the floor of 0.1 does not depend on the unit \\
\addlinespace
\multicolumn{4}{@{}l}{\textit{Quantile regression}}\\
\mt{QuantileRegression} & Own & Behaviour tests & Quantile forest; the raw quantiles, not conformalised \\
\mt{CQR} & Own, from \cite{romano2019cqr} & Behaviour tests & Quantile forest; calibration on the last quarter of the training rows; refit every 100 steps \\
\mt{EnCQR} & Port of \texttt{EnCQR()}, \href{https://github.com/FilippoMB/Ensemble-Conformalized-Quantile-Regression}{\nolinkurl{FilippoMB/Ensemble-Conformalized-Quantile-Regression}} d6622a2 \cite{jensen2022encqr} & Same intervals as the authors' function on 48 series with the same quantile models (difference 0) & A quantile forest on each of three disjoint subsets; the authors use LSTM and TCN networks \\
\mt{EnsCQR} & Own bootstrap variant & Behaviour tests & 25 bootstrap quantile models, median aggregation, one symmetric score; not the authors' algorithm \\
\mt{AdaptiveEnb\-MIMOCQR} & Own, following \href{https://github.com/Quilograma/AdaptiveEnbMIMOCQR}{\nolinkurl{Quilograma/AdaptiveEnbMIMOCQR}} \cite{sousa2022aenbmimocqr} & Online part equal to the reference step by step & Horizon 1; quantile forests in place of the authors' neural networks \\
\mt{HQR\_WACI} & Own, following \href{https://github.com/carlossebastianmartinez/HQR-WACI}{\nolinkurl{carlossebastianmartinez/HQR-WACI}} \cite{sebastian2024hqrwaci} & Width-adaptive level grid equal to the reference & $\gamma=0.02$, $\sigma=3$; three point forecasters (ridge, $k$ nearest neighbours, extremely randomised trees) in place of the authors' electricity-price forecasters \\
\mt{CQACP} & From the paper (Algorithm~1, equations 5--12) \cite{yu2026cqacp} & Each equation against an independent computation & The paper's settings; the authors' code is not public \\
\addlinespace
\multicolumn{4}{@{}l}{\textit{Similarity and regime}}\\
\mt{ResCP}, \mt{ResCP\_tuned} & Own, following \href{https://github.com/RobertoNeglia/reservoir-conformal-prediction}{\nolinkurl{RobertoNeglia/reservoir-conformal-prediction}} 1d8e560 \cite{neglia2026rescp} & Sampling core equal to the authors' class on 24 cases ($4\times10^{-16}$) & The authors' reservoir settings; \mt{ResCP\_tuned} chooses the temperature for each series on held-out residuals \\
\mt{KOWCPI} & Own, following the KOWCPI branch of \href{https://github.com/hamrel-cxu/SPCI-code}{\nolinkurl{hamrel-cxu/SPCI-code}} \cite{lee2025kowcpi} & Behaviour tests & 20 bootstrap models; bandwidth by AIC \\
\mt{CPTC} & Conformal layer ported from \href{https://github.com/Rose-STL-Lab/CPTC}{\nolinkurl{Rose-STL-Lab/CPTC}} f6925bf \cite{sun2025cptc} & Layer equal to the authors' function on their state-model outputs (648,279 values; difference 0) & A Markov-switching autoregression in place of the authors' deep switching model; the paper's rule for the order of the states \\
\mt{CP\_TSD} & Own, following the authors' code \cite{prinzhorn2024cptsd} & Behaviour tests & STL on the trailing window known at each step, not on the whole series; season from the autocorrelation \\
\addlinespace
\multicolumn{4}{@{}l}{\textit{Seasonal pools}}\\
\mt{CSP} & csp-forecaster \cite{cspforecaster,manokhin2026csp} & The package itself & Season length of the dataset's metadata; no season when the history is shorter than two seasons \\
\mt{CSP\_auto} & csp-forecaster with a set-up chosen per series & As above & Season (none, hour, declared) and target (levels or one-step changes) chosen by WIS on the last fifth of the training history \\
\mt{CSP\_auto\_acf} & As \mt{CSP\_auto} & As above & One more candidate season: the highest autocorrelation peak of the training part \\
\addlinespace
\multicolumn{4}{@{}l}{\textit{Baselines}}\\
\mt{NaiveInterval}, \mt{NaiveDiffInterval}, \mt{SeasonalNaiveInterval} & Own & Behaviour tests & Empirical quantiles of past values, of one-step changes around the last value, or of seasonal changes around the value one season ago \\
\mt{SMCI}, \mt{RMCI}, \mt{SeMCI} & Own & Behaviour tests & Empirical quantiles of all past values, the last 200, or the same-phase past values \\
\mt{Laplace\_skaters} & skaters 0.16.0 \cite{cotton_skaters} & The package itself & Package defaults, one step ahead \\
\end{longtable}
}

\section{Faults in conformal forecasting software}\label{app:software}
Table~\ref{tab:software} lists the faults that this study found in the software and code it ran or checked, together
with the faults in time-series and forecasting software found by the audit of thirteen packages behind the \href{https://github.com/valeman/pyconformal}{pyconformal}
library \cite{manokhin2026pyconformalpaper}. Coverage is at a 90\% target and miss rates at a 10\% target.

One fault deserves a note, because two widely used libraries share it: a clipped working level in adaptive conformal
inference. The working level of ACI moves by a fixed step after every outcome and may leave $[0,1]$; at or below zero
the interval is the whole real line. The guarantee of Gibbs and Cand\`es \cite{gibbs2021adaptive}, a long-run miss rate
close to the target for any sequence, needs every miss to lower the level by the full step. When an implementation
clips the level to $[0,1]$, a miss near the boundary is charged less than a full step, and on a drifting series the
next interval can miss again. On stationary data the clip rarely binds, so ordinary tests do not show it: the guarantee
under drift, which is the reason to use the method, is the part that is lost. The capped configurations in this study
(marked $^\ddagger$ in Table~\ref{tab:ranking}) clip in the same way and are labelled ``no formal guarantee''.

\begin{table}[ht]
\centering
\caption{Faults in conformal forecasting software and code. Source: S, this study; P, the audit behind \href{https://github.com/valeman/pyconformal}{pyconformal}
\cite{manokhin2026pyconformalpaper}.}\label{tab:software}
\footnotesize
\renewcommand{\arraystretch}{1.2}
\begin{tabularx}{\textwidth}{@{}>{\raggedright\arraybackslash}p{2.9cm}>{\raggedright\arraybackslash}X>{\raggedright\arraybackslash}p{4.6cm}c@{}}
\toprule
\textbf{Software} & \textbf{Fault} & \textbf{Effect} & \textbf{Source} \\
\midrule
StatsForecast 2.1.1, MLForecast 1.1.0 & Interval half-width is the plain empirical quantile of past errors, without the finite-sample correction; two calibration windows by default; no warning & Sold as 90\%, the intervals cover 63--65\% by default (4,000 series) and 86\% with 20 windows & P \\
Darts 0.48.1 & With too few calibration errors for a valid finite interval, the largest error is used, with no warning & 75\% coverage at 90\% with 3 calibration points; the default setting is correct & P \\
MAPIE 1.6.0 & ACI clips its working level to $[0,1]$ & Miss rate 13.7\%, 19.8\% and 33.4\% on three drifting sequences, where the theorem allows 10.6\%; unclipped 10.1\% & P \\
TorchCP 1.2.1 & ACI holds its level inside $[1/(n+1), 0.9999]$; its AgACI carries no state between steps and gives all experts the same weight & ACI miss rate 14.0\% with random-walk errors (bound 10.6\%); AgACI miss rate 27.5--44.5\% on drifting sequences & P \\
Nixtla conformalforecast 0.1.0 & Unbounded intervals stored as $\pm10^{300}$; cells with no interval left out of coverage, width and Winkler score; outer levels refused when fewer than $\lceil 1/\alpha\rceil$ residuals & Infinite intervals pass every finiteness check and always count as covering; the split method refuses the outer levels on \prelim{31\%} of series & S \\
conformalForecast (R) & Adaptive method returns infinite intervals with the paper's tuned setting; the clip used in the paper is not in the package; weighted split returns a missing value between two infinite scores; summaries remove missing values by default & \prelim{24--45\%} of intervals infinite on the paper's AR(2) example; the package does not reproduce the paper's numbers for that method & S \\
Code of the AgACI paper & Infinite expert bounds set to $\pm1000$ before aggregation; for the length tables, infinite bounds replaced using the largest residual of the whole test period & Reported lengths use test-period information; clipped methods carry no guarantee & S \\
Released pipeline of ResCP & Residuals clipped to quantiles computed over a table that includes the test period, and the test forecast rebuilt from them & Test outcomes enter the forecast; Winkler score of a split interval lower by about \prelim{7\%} (90\%) and \prelim{10\%} (95\%) & S \\
BCACI (paper) & Quantile level $1-\alpha_t$ above one after a run of misses, a case the paper does not define & Whole real line on \prelim{29\%} of steps at the 98\% level if read literally; no guarantee if capped & S \\
EnsCQR (widely copied) & The bootstrap variant is not the algorithm of the EnCQR paper & Two different methods under one name & S \\
\bottomrule
\end{tabularx}
\end{table}

\bibliographystyle{plainnat}
\bibliography{refs_base,refs_added}

\end{document}